\pdfoutput=1
\documentclass[11pt]{article}
\usepackage[a4paper,margin=2.3cm]{geometry}
\usepackage{amscd,amsmath,amssymb,amsthm,booktabs,array,mathrsfs}
\usepackage{dsfont}
\usepackage{arydshln}
\usepackage{tikz}
\usepackage[colorlinks=true,linkcolor=blue,citecolor=blue,urlcolor=blue]{hyperref}
\usepackage{graphicx}

\numberwithin{equation}{section}
\newtheorem{theorem}{Theorem}[section]
\newtheorem{proposition}[theorem]{Proposition}
\newtheorem{lemma}[theorem]{Lemma}
\newtheorem{corollary}[theorem]{Corollary}
\theoremstyle{definition}

\theoremstyle{remark}
\newtheorem{remark}{Remark}
\newcounter{inp}
\renewcommand{\theinp}{(I\arabic{inp})}
\newcommand{\inpitem}[1]{\item[\refstepcounter{inp}\theinp\label{#1}]}

\def\bea{\begin{eqnarray}}
	\def\eea{\end{eqnarray}}
\def\be{\begin{equation}}
	\def\ee{\end{equation}}
\def\ba{\begin{align}}
	\def\ea{\end{align}}
\def\bse{\begin{subequations}}
	\def\ese{\end{subequations}}

\newcommand{\nn}{\nonumber}

\def\({\left(}
\def\){\right)}
\def\[{\left[}
\def\]{\right]}

\newcommand{\p}{\partial}

\newcommand{\IR}{\mathbb{R}}

\newcommand{\IZ}{\mathbb{Z}}

\newcommand{\IN}{\mathbb{N}}

\newcommand{\IP}{\mathbb{P}}

\newcommand{\cD}{\mathcal{D}}

\newcommand{\cW}{\mathcal{W}}

\newcommand{\cO}{\mathcal{O}}

\newcommand{\cA}{\mathcal{A}}

\newcommand{\ch}{\mathrm{ch}}
\newcommand{\PT}{\mathrm{PT}}
\newcommand{\GV}{\mathrm{GV}}
\newcommand{\Om}{\Omega}
\newcommand{\bOm}{\overline\Omega}
\newcommand{\hq}{\hat q}
\newcommand{\q}{{\rm q}}   %
\newcommand{\Z}{\mathbb Z}
\def\btau{\bar \tau}

\def\tmu{\tilde\mu}
\def\bfv{\boldsymbol{v}}
\def\bfu{\boldsymbol{u}}
\def\bfw{\boldsymbol{w}}

\def\hint{h^{\rm (int)}}

\def\han{h^{\rm (an)}}
\def\hh{h^{(0)}}
\def\hhp{h^{(0)\prime}}
\def\thh{\tlh^{(0)}}

\def\thh{\tlh^{(0)}}
\def\than{\tlh^{\rm (an)}}
\def\thh{\tlh^{(0)}}

\def\whh{\widehat h}

\newcommand{\tlh}{\tilde h}
\def\than{\tlh^{\rm (an)}}
\def\thh{\tlh^{(0)}}

\newcommand{\rmR}{\mathrm{R}}
\def\rmRi#1{\rmR^{(#1)}}
\def\gi#1{g^{(#1)}}
\def\vwgi#1{\mathfrak{g}_{#1}}
\def\Gi#1{G^{(#1)}}
\def\chGi#1{\check G^{(#1)}}
\def\ths#1{\theta^{(#1)}}

\newcommand\blfootnote[1]{%
	\begingroup
	\renewcommand\thefootnote{}\footnote{#1}%
	\addtocounter{footnote}{-1}%
	\endgroup
}

\title{\vspace{-2cm}\includegraphics[width=0.22\textwidth]{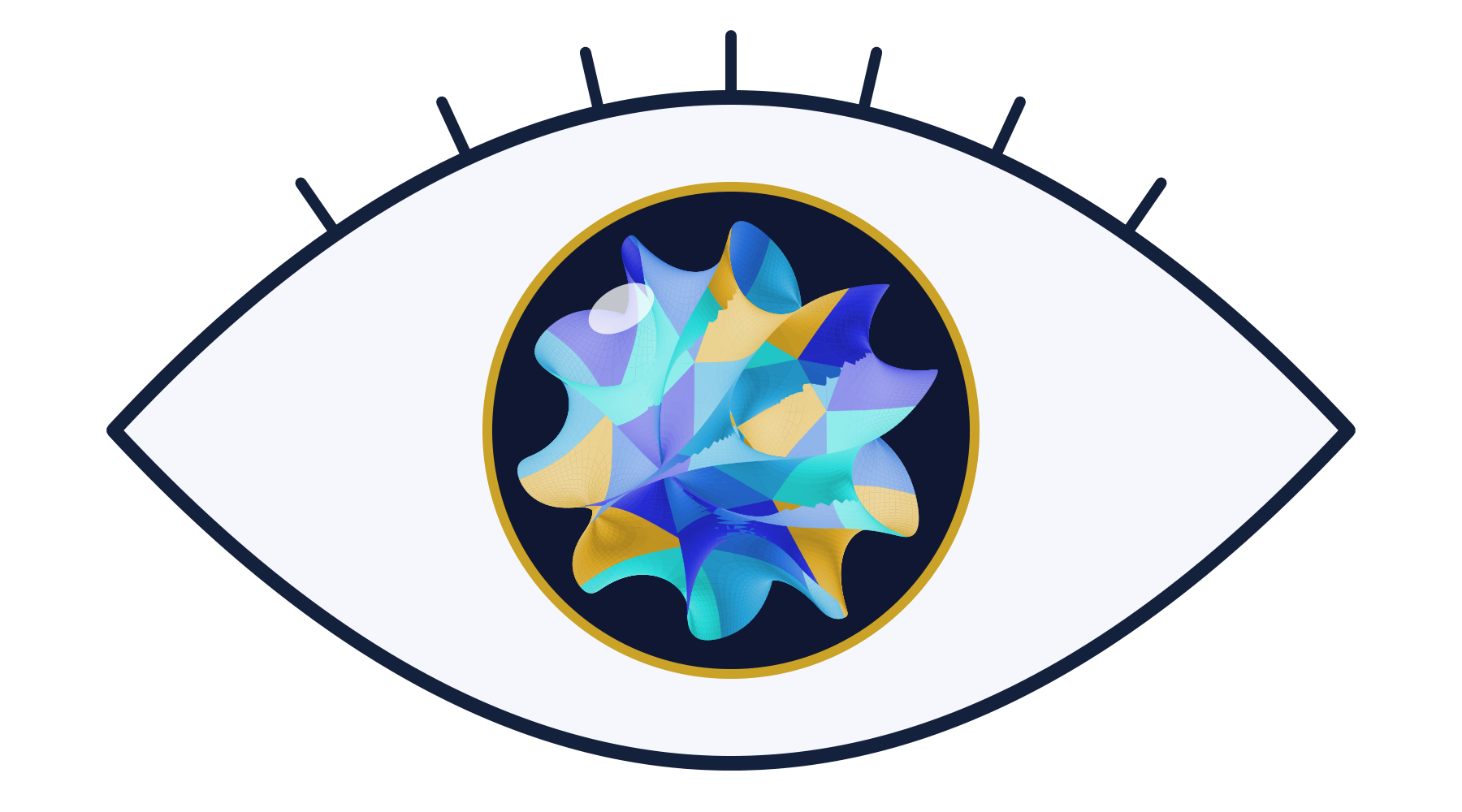}\\[2mm]
	Rank-three D4-D2-D0 invariants on the decantic threefold}
\author{Sergei Alexandrov$^{1}$, Albrecht Klemm$^{2}$ and Boris Pioline$^{3}$\\[6pt]
	\emph{for the CYCLOPS Collaboration}
	\blfootnote{The results herein were first announced 
		in \cite{Alexandrov:2026ubk} and documented in a preliminary draft 
		made available on the CYCLOPS collaboration public GitHub repository~\cite{CYCLOPS:h3}. 
		Data and code supporting the present article are available from the same resource.}
	\\[9pt]
\small $^1$ Laboratoire Charles Coulomb (L2C), Universit\'e de Montpellier, CNRS, F-34095 Montpellier, France\\[2pt]
\small $^2$ School of Mathematical and Physical Sciences, University of Sheffield,\\
\small Sheffield S3 7RH, United Kingdom\\[2pt]
\small $^3$ Laboratoire de Physique Th\'eorique et Hautes \'Energies (LPTHE),\\
\small CNRS \& Sorbonne Universit\'e, 4 place Jussieu, 75005 Paris, France}

\date{December 25, 2026}

\begin{document}
\maketitle

\begin{abstract}
We determine the generating function of D4-D2-D0 indices (also called rank 0 Donaldson--Thomas or MSW invariants) 
with three units of D4-brane charge on the degree 10 hypersurface in weighted projective space $\IP_{11125}$. 
As predicted by S-duality, we find that the generating function $h_3$ 
is a mock modular form of weight $-3/2$ and depth two, 
thus providing the first test of depth-two mock modularity on a compact Calabi--Yau threefold. 
This result is achieved by deriving a wall-crossing identity for rank $-1$ Donaldson--Thomas invariants 
and MSW invariants of arbitrary D4-brane charge. This identity allows us to compute
all polar terms of $h_3$ from Gopakumar--Vafa invariants of sufficiently large genus. 
Combined with an explicit solution of the modular anomaly, constructed from
the generating functions of rank 1 and rank 2 MSW invariants, and
of the $SU(2)$ and $SU(3)$ Vafa--Witten invariants of 
$\mathbb P^2$, this uniquely fixes $h_3$. 
Non-polar coefficients obtained independently by wall-crossing confirm its expansion
and provide a stringent test of the result. 
\end{abstract}

\newpage

\tableofcontents

\section{Introduction}\label{sec:intro}
In type IIA string theory on a Calabi--Yau (CY) threefold $X$, bound states of D4, D2 and D0-branes 
are counted by BPS indices which coincide with the rank-zero generalized Donaldson--Thomas (DT) invariants of $X$. 
Upon lifting to M-theory, these states arise from an M5-brane wrapped on a divisor $\cD_p\in H_4(X,\IZ)$, 
and the indices with fixed D4-brane charge $p$ are encoded in the elliptic genus of the resulting
two-dimensional (MSW) superconformal field theory~\cite{Maldacena:1997de}. 
Naively, S-duality of type IIB string theory would then predict that their
generating functions $h_p(\tau)$ are \emph{vector-valued\footnote{In this informal introduction 
		we suppress from the notation the vector index $\mu$ which keeps track of the D2-brane charge, modulo spectral flow. 
		The vector-valued $h_{p,\mu}$ is obtained by decomposing the elliptic genus on a basis of theta functions labeled by $\mu$.} 
modular forms} of weight $-\tfrac32$. 
However, the real story turns out to be much more interesting!

The conclusion about modularity of the generating functions is actually true only 
for \emph{irreducible} divisors.
This is the case considered, for example, in the works~\cite{Gaiotto:2006wm,deBoer:2006vg,Gaiotto:2007cd,Alexandrov:2012au}.
In more general cases, $h_p(\tau)$ was shown to be instead a \emph{mock} modular form, with \emph{depth}
determined by the degree of reducibility $r$ of the divisor \cite{Alexandrov:2016tnf,Alexandrov:2018lgp}.\footnote{The adjective
	\emph{mock} means that the function acquires an anomaly under modular transformations of a special type
	determined by one or several ordinary modular form(s) (sometimes called \emph{shadows})
	while the \emph{depth} measures the level at which these modular forms are hidden in the anomaly. 
	Equivalently, it is equal to the number of iterated integrals to be applied on the shadows
	in order to construct a non-holomorphic \emph{modular completion} of the mock modular form.
	In particular, the usual modular forms can be viewed as mock modular forms of depth zero,
	while Ramanujan's mock theta functions have depth 1~\cite{Zwegers-thesis,MR2605321}. 
	See \cite{Alexandrov:2025sig} for a review and applications to BPS state counting.}
In the one-parameter case $h_{1,1}(X)=1$, the case we deal with in this work, this simply means that
for $\cD_p=rH$, where $H$ is the primitive element of the Picard group, the depth is equal to $r-1$.

A remarkable fact is that mock modularity is just as restrictive as the usual modularity.
Namely, once the modular anomaly is specified, both modular and mock modular forms of negative weight turn out to be uniquely  
determined by their \emph{polar terms}, those which appear in the Fourier expansion with a negative power of 
the expansion parameter $\q=e^{2\pi i\tau}$. This fact has been used in 
\cite{Gaiotto:2006wm,Gaiotto:2007cd,Collinucci:2008ht,VanHerck:2009ww,Alexandrov:2022pgd,Alexandrov:2023zjb,McGovern:2024kno,McGovern:2026msw} 
(see also \cite{CYCLOPS:aesz51,CYCLOPS:x322})
to find the modular generating function $h_1$
of D4-D2-D0 indices with unit D4-brane charge (called rank 1 MSW invariants) 
for several one-parameter CY threefolds.
Later, in \cite{Alexandrov:2023ltz} the first examples of mock modular generating functions $h_{2}$ were determined 
for two compact CY threefolds: the octic $X_8$ and the decantic $X_{10}$. 
Recently, $h_2$ was also determined for the quintic $X_5$ \cite{CYCLOPS:h2polarX5}. 
However, going to higher D4-brane charge requires addressing two problems.

First, one has to solve the modular anomaly equation, i.e. to find an \emph{arbitrary}
mock modular form with the specified modular anomaly. Once this is accomplished, 
the actual function can differ from the solution by at most an ordinary modular form.
In the one-parameter case, for $r=2$ a solution of the modular anomaly equation was constructed in 
\cite{Alexandrov:2022pgd} (and then used in \cite{Alexandrov:2023ltz} to find $h_2$ for $X_8$ and $X_{10}$), 
and for any integer $r$ it was found in \cite{Alexandrov:2024wla}.
Its specialization to $r=3$ will be described in Section \ref{sec:mock}.

The second (and most complicated) problem is to compute the polar terms of the generating functions.
A rigorous and systematic way to do this was developed in \cite{Alexandrov:2023zjb}. It is based 
on wall-crossing for stable pair classes, i.e. classes with $-1$ unit
of D6-brane charge, vanishing D4 charge and arbitrary D2-D0 charges. 
The idea is that for charges close to the Castelnuovo bound 
there is a chamber in the space of Bridgeland stability conditions (or more accurately,
on its boundary, given by weak, tilt-stability conditions) where the corresponding invariants vanish. 
Then their values at large volume, given by the Pandharipande--Thomas (PT) invariants, 
can be obtained by summing over all wall-crossing contributions 
appearing in going from the empty chamber to the large volume chamber~\cite{Feyzbakhsh:2022ydn}.
By imposing appropriate conditions on charges, one can ensure that the decay products contain only
PT invariants of lower charges and rank 0 DT invariants with 
D4-brane charges $r'\le r$.
Solving for a rank 0 DT invariant of interest, one can express it through other invariants, 
which in turn can be computed by other means such as MNOP formula \cite{Maulik:2003rzb,Maulik:2004txy,Pandharipande:2012re}
and direct integration \cite{Yamaguchi:2004bt,Huang:2006hq}.\footnote{
Direct integration computes Gopakumar--Vafa (GV) invariants and the MNOP formula converts them into PT invariants.}
This strategy was implemented in \cite{Alexandrov:2023zjb}, where an explicit theorem was proven for the special case
where only rank 0 DT invariants of unit D4-brane charge are allowed to contribute.
This was later extended to $r=2$ in \cite{Alexandrov:2023ltz}, giving access to the depth one mock modular form $h_2$. 
But finding generating functions $h_r$ with $r\ge 3$ requires a yet further extension of this theorem.

In fact, even if such an extension is found, this may not yet be sufficient 
because the actual computation of the polar terms may require the knowledge of GV invariants 
of a very high genus and degree. On the other hand, direct integration is known to stop at a certain genus $g_{\rm max}$
for lack of a sufficient number of boundary conditions needed to fix the holomorphic ambiguity
in the solution of the holomorphic anomaly equations for topological string free energies.
The knowledge of each $h_r$ provides new boundary conditions \cite{Alexandrov:2023zjb}
and allows us to push $g_{\rm max}$ to some higher, but still finite value. 
In most cases, this is the main bottleneck restricting our ability to compute 
polar terms and hence to determine the generating functions $h_r$.

In this paper we address the above problems and find the first example of 
a generating function of MSW invariants with 3 units of D4-brane charge. 
Our result confirms that it is a depth two mock modular form with precisely the modular weight, 
multiplier system and shadow predicted by S-duality. 
We achieve  this result for the decantic threefold $X_{10}$, which is 
the first natural candidate to try. First, it is one of a few threefolds for which $h_2$
has been found, which is a necessary ingredient for all higher generating functions as it appears in the expression
for their modular anomaly.
Second, the vector index $\mu$ runs in general over $\kappa r$ values, 
where $\kappa=H^3$, which for the decantic is equal to the smallest possible value, namely $\kappa=1$. 
Thus, in this case we need to deal with the vectors of smallest size.
Moreover, the space of vector-valued modular forms in which $h_{r,\mu}$ 
lives has one of the smallest dimensions among the hypergeometric models~\cite{Alexandrov:2022pgd}, 
see Table~\ref{tab:dims}.\footnote{Only $X_{6,6}$, which also has $\kappa=1$, has fewer
polar terms, but there direct integration does not reach high enough genus to fix even $h_2$.}
\begin{table}[ht]
\centering
\renewcommand{\arraystretch}{1.15}
\begin{tabular}{|l|c|c|c|c|c|c|c|}
\hline
$X$ & $\kappa$ & $r=1$ & $r=2$ & $r=3$ & $r=4$ & $r=5$ & $r=6$\\\hline
$X_8$ & 2 & 4 & 13 & 31 & 64 & 116 & 203\\
$X_{10}$ & 1 & 2 & 7 & 11 & 25 & 37 & 70\\
$X_{6,6}$ & 1 & 1 & 5 & 8 & 19 & 29 & 58\\
\hline
\end{tabular}
\caption{Dimension of the space of vector-valued modular forms that fixes $h_r$ (number of polar terms minus number of
constraints), from Tables~1 and~2 of~\cite{Alexandrov:2022pgd}. $X_8$ and $X_{6,6}$ are given for reference.}
\label{tab:dims}
\end{table}

To get the generating function $h_3$, we combine two ingredients:
\begin{itemize}
\item 
a solution of the modular anomaly equation found in \cite{Alexandrov:2024wla}, which expresses
$h_3$ in terms of $h_1$, $h_2$, and the Vafa--Witten invariants of 
the complex projective space $\mathbb P^2$ with gauge group $SU(2)$ and $SU(3)$ 
(the former being directly related to the generating series of Hurwitz class numbers \cite{Klyachko:1991,Yoshioka:1994,Vafa:1994tf}), 
up to an ordinary (weak, vector valued) modular form fixed by the polar terms (Section~\ref{sec:mock});

\item 
an extended version of the wall-crossing theorem for PT invariants~\cite[Theorem~1]{Alexandrov:2023ltz}, 
which allows contributions from rank-zero factors of arbitrary D4 charge 
(Theorem~\ref{thm:genrank}) and its further refinement (Proposition~\ref{lem:refined}). 
\end{itemize}
With the GV invariants of $X_{10}$ obtained by direct integration to genus 105, 
Theorem \ref{thm:genrank} allows us to compute all eleven polar terms of $h_3$, which fix the generating function completely.
On top of that, applied with $r=3$ and 4, the same theorem also determines five non-polar coefficients,
while Proposition~\ref{lem:refined} furnishes a few additional relations between all these invariants
(Proposition~\ref{prop:extended}).
As a result, we are able not only to determine the generating function, but also test it 
by comparing the found non-polar terms with the expansion of the corresponding mock modular form.

The paper is organized as follows. In the next section we recall the definition and properties of the generating functions
and describe a solution of their modular anomaly equation.
In Section \ref{sec:thm} we state the wall-crossing theorem involving MSW invariants of any given D4-brane charge
and explain how it is used to compute these invariants.
In Section \ref{sec:X10} we describe the geometric data and the known generating functions of $X_{10}$.
In Section \ref{sec:fix} we compute the polar terms and determine $h_3$,
while in Section \ref{sec-disc} we present our conclusions.
In Appendix \ref{app:proof} we prove Theorem~\ref{thm:genrank} and related propositions,
in Appendix \ref{app:compare} we compare its conditions with the ones existing in the literature, 
and in Appendix \ref{app:second} we provide an alternative representation of $h_3$
based on a different solution of the anomaly equation from \cite{Alexandrov:2024wla}, 
which is necessary to go to higher $r$.

\section{Mock modularity of D4-D2-D0 invariants}\label{sec:setting}

In this section we introduce the generating function of D4-D2-D0 BPS indices, 
describe their modular properties and present a solution of the modular anomaly equation that they satisfy.
From the very beginning we restrict ourselves to one-parameter CY threefolds and denote by $H$ the generator
of $\Lambda=H^2(X,\IZ)=H\IZ$, $\kappa=\int_X H^3$ the intersection number and $c_2:=c_2(X)\cdot H$ the second Chern class number.
The solution of modular anomaly will be given only for $\kappa=1$, the case relevant for $X_{10}$, 
since in this case it can be presented in a particularly simple form.
A more general review can be found in \cite{Alexandrov:2025sig}.

\subsection{Generating functions}
\label{sec-genfun}

A bound state of D4, D2 and D0-branes on a CY threefold with D4-charge $r$ is 
characterized by a Chern character $\gamma=(0,rH,\ch_2,\ch_3)$ of rank zero, which plays the role of the charge vector. 
Its D2-charge $q=-\ch_2\cdot H$ takes values in $\IZ+\tfrac{\kappa r^2}{2}$. 
Under spectral flow, i.e. tensoring with $\cO(H)$, $q$ shifts by $\kappa r$
while the BPS indices stay invariant.
We denote by $\mu\in\Z/\kappa r\Z$ the residue class of $q-\tfrac{\kappa r^2}{2}$ under this transformation, 
and define the invariant D0-charge
\begin{equation}
\hq_0=\ch_3-\frac{q^2}{2\kappa r}+\frac{c_2 r}{24},
\end{equation}
which is not affected by the spectral flow. It 
takes values in the shifted lattice
\begin{equation}\label{eq:q0lattice}
\hq_0\in\frac{\chi(D_r)}{24}-\frac{\mu^2}{2\kappa r}-\frac{r\mu}2+\Z \, ,
\end{equation}
where $\chi(D_r)=\kappa r^3+c_2 r$
and, due to the Bogomolov-Gieseker inequality,  is bounded by
\be 
\hq_0\le\hq_0^{\max}=\frac{\chi(D_r)}{24}\, .
\label{MSWbound}
\ee 

MSW invariants are the large volume limit $\Om_\infty(\gamma)$ of integer valued rank 0 generalized DT invariants $\Om_\sigma(\gamma)$, which
count $\sigma$-semi-stable objects of class $\gamma$ with respect
to a suitable  stability condition $\sigma$. They are related to Joyce's rational invariants 
by the multicover formula~\cite{Joyce:2008pc}
\begin{equation}\label{eq:multicover}
	\bOm_\sigma(\gamma)=\sum_{d|\gamma}\frac{\Om_\sigma(\gamma/d)}{d^2}.
\end{equation}
By spectral flow invariance, we can write $\Om_\infty(\gamma)=\Om_{r,\mu}(\hq_0)$
and similarly for their rational version.
Then the bound \eqref{MSWbound} allows us to define the vector valued generating functions
\be 
\begin{split}
\hint_{r,\mu}(\tau)=&\, \sum_{\hq_0\le\hq_0^{\max}}\Om_{r,\mu}(\hq_0)\,\q^{-\hq_0},
\\
h_{r,\mu}(\tau)=&\, \sum_{\hq_0\le\hq_0^{\max}}\bOm_{r,\mu}(\hq_0)\,\q^{-\hq_0},
\end{split}
\ee 
where $\q=e^{2\pi i\tau}$.
As a consequence of derived duality for coherent sheaves, they 
are invariant under $\mu\mapsto -\mu$. 
Therefore, they have only $\lfloor\frac{\kappa r}{2}+1\rfloor$ independent components, which can be labeled by 
$0\le\mu\le \kappa r/2$.

\subsection{Modular anomaly and its solution}\label{sec:mock}

The generating functions of rational invariants $h_{r,\mu}$, in contrast to $\hint_{r,\mu}$, have been shown to
possess rich and beautiful modular properties. 
It turns out that S-duality restricts them to be
mock modular forms of depth $r-1$, weight $-3/2$ and multiplier system that can be found, for example, in
\cite[Eq.(2.18)]{Alexandrov:2022pgd}.
This implies that for $r>1$ their modular transformation acquires an anomaly. 
Instead of providing its explicit expression, the best way to characterize the mock modular properties of $h_{r,\mu}$
is to give expressions for their \emph{modular completions} $\whh_{r,\mu}$, non-holomorphic functions that transform as 
the standard modular forms and reduce to $h_{r,\mu}$ in the $\tau_2\to\infty$ limit (perhaps up to a finite number of terms).
The main result of \cite{Alexandrov:2016tnf,Alexandrov:2018lgp} was to find $\whh_{r,\mu}$ in terms of 
the generating functions of lower charges, $h_{r',\mu}$ with $r'\le r$. 
The resulting expressions have the following schematic form 
\be
\whh_{r,\mu}(\tau,\btau)=h_{r,\mu}(\tau)+ \sum_{n=2}^{r}\sum_{\sum_{i=1}^n r_i=r}
\sum_{\{\mu_i\}}
\rmRi{r_1,\dots,r_n}_{\mu,\mu_1,\dots,\mu_n}(\tau, \btau)
\prod_{i=1}^n h_{r_i,\mu_i}(\tau),
\label{exp-whh}
\ee
where the sum goes over all ordered partitions of $r$ into positive integers and 
the coefficients $\rmRi{r_1,\dots,r_n}_{\mu,\mu_1,\dots,\mu_n}$ are certain indefinite theta series 
constructed from the so-called generalized error functions~\cite{Alexandrov:2016enp,Nazaroglu:2016lmr}.
An explicit expression for the coefficients can be found in \cite{Alexandrov:2024jnu} where the original construction
of \cite{Alexandrov:2018lgp} was significantly simplified.

The result \eqref{exp-whh} can be seen as an iterative system of modular anomaly equations on $h_{r,\mu}$
because it can be used to find these generating functions.
Of course, for any fixed $r$, the equation \eqref{exp-whh} determines $h_{r,\mu}$ only up to a holomorphic modular form.
In other words, if $\han_{r,\mu}$ is an \emph{arbitrary} solution of \eqref{exp-whh}, 
the generating function can be represented as 
\be
h_{r,\mu}=\han_{r,\mu}+\hh_{r,\mu},
\label{han}
\ee
where $\hh_{r,\mu}$ is a weakly holomorphic modular form.
Since such modular forms form a linear space of dimension bounded from above by the number of independent polar terms,
$\hh_{r,\mu}$ can be uniquely fixed by computing the polar terms of $h_{r,\mu}$.
Proceeding in this way, one can in principle determine all generating functions.

An important observation is that, upon substitution of \eqref{han} for $r'<r$ into \eqref{exp-whh},
the r.h.s. depends on all holomorphic modular ambiguities $\hh_{r',\mu}$ of lower charges.
Therefore, any solution of the modular anomaly equations can at best be represented as a polynomial in $\hh_{r',\mu}$.
At this point it turns out to be convenient to make a trivial redefinition 
\be
\tlh_{r,\mu}(\tau) =
(-1)^{(r-1)\mu }h_{r,\tmu(r)}(\tau),
\qquad
\tmu(r) = \mu - \frac12\,\kappa r(r-1),
\label{def-tgi}
\ee
and similarly for $\han_{r,\mu}$ and $\hh_{r,\mu}$.
Then a solution to \eqref{exp-whh} can be written as \cite{Alexandrov:2024wla} 
\be
\than_{r,\mu}(\tau)=\sum_{n=2}^{r}\sum_{\sum_{i=1}^n r_i=r}
\sum_{\{\mu_i\}}
\gi{r_1,\dots,r_n}_{\mu,\mu_1,\dots,\mu_n}(\tau)
\prod_{i=1}^n \thh_{r_i,\mu_i}(\tau),
\label{exp-hg}
\ee
where $\gi{r_1,\dots,r_n}_{\mu,\mu_1,\dots,\mu_n}$, dubbed \emph{anomalous coefficients}, should satisfy 
a system of modular anomaly equations similar to \eqref{exp-whh} \cite[Eq.(3.3)]{Alexandrov:2024wla},
which in particular implies that they are mock modular forms of depth $n-1$.
In this way the problem of solving \eqref{exp-whh} is reformulated as the problem of finding these anomalous coefficients.
The main difference between the two seemingly similar problems is that the latter is universal and does not require fixing 
any modular ambiguity: any difference between two solutions can be absorbed into a redefinition of $\hh_{r',\mu}$
with $r'\ge r=\sum_{i=1}^n r_i$.

In \cite{Alexandrov:2024wla} two systems of solutions for anomalous coefficients have been constructed.
One is given in terms of indefinite theta series and is completely general. The price to pay for generality 
is that it is somewhat complicated and requires computing a certain unrefined limit, which has been done explicitly only for $n\le 3$. 
The second is simpler but works only for two branches: 
i) $n=2$ and ii) arbitrary $n$ but all $\kappa r_i=1$.
In the main text we stick to the second solution, which is sufficient to get $h_{3,\mu}$ for $X_{10}$, 
and provide an alternative construction based on the first solution 
in Appendix~\ref{app:second}.

The second solution is based on the observation that the modular anomaly equations for the anomalous coefficients
with $\kappa r_i=1$ form a closed system and coincide 
with the modular anomaly equations for the normalized generating functions of $SU(n)$ Vafa--Witten invariants 
on the projective plane $\IP^2$ \cite{Alexandrov:2019rth}
\be
\vwgi{n,\mu}(\tau) = \eta^{3n}(\tau)\,h^{\IP^2}_{n,\mu}(\tau),
\label{def-VWnorm}
\ee
where $\eta(\tau)$ is the Dedekind eta function.
This allows us to identify
\be
\gi{1,\dots,1}_{\mu}= 3^{1-n}\vwgi{n,\mu}(\tau).
\label{rel-tggP2-n}
\ee
On the other hand, for $n=2$ and generic $\kappa$, $r_1$ and $r_2$, 
a solution for the anomalous coefficient can be written as 
\be
\gi{r_1,r_2}_{\mu,\mu_1,\mu_2}(\tau)=r_0\,\delta^{(\kappa r_0)}_{\Delta\mu}
\Gi{\kappa_{12}}_{\mu_{12}}(\tau),
\label{sol-n=2}
\ee
where $\delta^{(n)}_x=\delta_{x\!\!\mod n}$, $r_0=\gcd(r_1,r_2)$, 
$\kappa_{12}=\kappa r r_1 r_2/(2r_0^2)$, $\Delta\mu=\mu-\mu_1-\mu_2$,
$\mu_{12}$ runs over $2\kappa_{12}$ values and is given by \cite[Eq.(D.24)]{Alexandrov:2024wla},
and $\Gi{\kappa}_{\mu}$ is a vector valued mock modular form 
of weight 3/2 with the shadow proportional to the following unary holomorphic theta series
\be
\ths{\kappa}_\mu(\tau)
=\sum_{k\in 2\kappa\IZ+\mu}\q^{\frac{k^2}{4\kappa} }.
\label{deftheta-kap}
\ee
Such mock modular forms can be identified with the mock modular forms of optimal growth constructed in \cite{Dabholkar:2012nd}.
In particular, for $\kappa$ prime $\Gi{\kappa}_{\mu}$ is obtained by applying a Hecke-like operator to 
\be 
\Gi{1}_{\mu}=\frac13\, \vwgi{2,\mu}=H_\mu:=\sum_{N\in-\mu^2+4\IN}H(N)\q^{N/4},
\label{Hmu}
\ee 
where $H_\mu$ is the generating function of Hurwitz class numbers $H(N)$
(with $H(0)=-\tfrac1{12}$) \cite{Zagier:1975}
known to encode the normalized generating function of $SU(2)$ Vafa--Witten invariants on $\IP^2$ \cite{Vafa:1994tf}.

\subsubsection{Solution for $h_3$ at $\kappa=1$}
\label{sec-solh3k1}

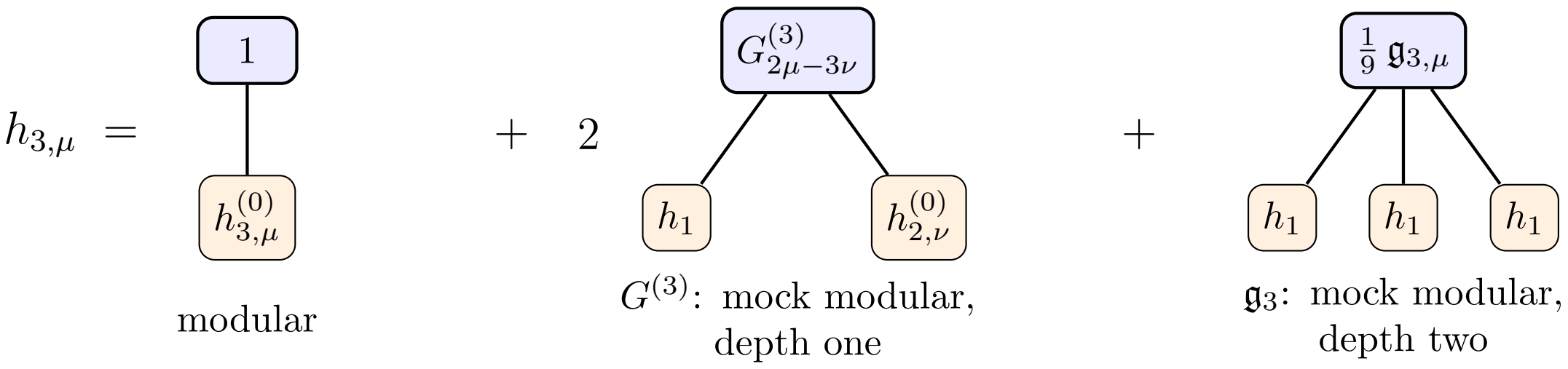
\begin{figure}[ht]
	\centering
	\begin{tikzpicture}[yscale=0.76,
		root/.style={draw, rounded corners, thick, minimum width=9mm, minimum height=6mm, fill=blue!8},
		leaf/.style={draw, rounded corners, minimum height=6mm, fill=orange!12},
		lab/.style={font=\small, midway, fill=white, inner sep=1.5pt},
		every node/.style={font=\small}]
		\node[root] (a) at (0,0) {$1$};
		\node[leaf] (a1) at (0,-2) {$\hh_{3,\mu}$};
		\draw[thick] (a) -- (a1);
		\node[align=center, text width=4.2cm] at (0,-3.2) {modular};
		\node at (3.1,-1) {\large $2$};
		\node[root] (b) at (5,0) {$\Gi{3}_{2\mu-3\nu}$};
		\node[leaf] (b1) at (3.9,-2) {$h_1$};
		\node[leaf] (b2) at (6.1,-2) {$\hh_{2,\nu}$};
		\draw[thick] (b) -- (b1); \draw[thick] (b) -- (b2);
		\node[align=center, text width=4.2cm] at (5,-3.2) {$\Gi{3}$: mock modular,\\ depth one};
		\node[root] (c) at (10.5,0) {$\tfrac19\,\vwgi{3,\mu}$};
		\node[leaf] (c1) at (9.4,-2) {$h_1$};
		\node[leaf] (c2) at (10.5,-2) {$h_1$};
		\node[leaf] (c3) at (11.6,-2) {$h_1$};
		\draw[thick] (c) -- (c1); \draw[thick] (c) -- (c2); \draw[thick] (c) -- (c3);
		\node[align=center, text width=4.2cm] at (10.5,-3.2) {$\mathfrak g_3$: mock modular,\\ depth two};
		\node at (2.4,-1) {\large $+$};
		\node at (8.1,-1) {\large $+$};
		\node at (-1.6,-1) {\large $h_{3,\mu}\;=$};
	\end{tikzpicture}
	\vspace{-0.4cm}
	\caption{Structure of the solution~\eqref{eq:h3AB} of the modular anomaly equation. Each tree is a splitting of
		the D4 charge $r=3$ with $\hh_{r_i}$ assigned to its leaves
		and $g^{(r_1,\dots,r_n)}$ to its vertex. The coefficient $G^{(3)}$, for the splittings $1+2$ and $2+1$,
		is a mock modular form of depth one. 
		The coefficient $\mathfrak g_3$, the generating function of $SU(3)$ Vafa--Witten
		invariants of $\mathbb P^2$, is mock modular of depth two. Only the first term, with a single leaf, is a genuine modular form.}
	\label{fig:trees}
\end{figure}

Combining the above ingredients, it is easy to  write a solution for $h_{3,\mu}$ in the case where $\kappa=1$.
It takes the following form
\begin{equation}\label{eq:h3AB}
	h_{3,\mu}=h^{(0)}_{3,\mu}+2 h_1\sum_{\nu=0,1}(-1)^\nu G^{(3)}_{2\mu-3\nu} h^{(0)}_{2,\nu-1}+\tfrac19\,\vwgi{3,\mu}\,h_1^3,
\end{equation}
where the sign factor and the index shift in the second term are due to the redefinition \eqref{def-tgi}.
The three terms correspond to the three possible partitions of the D4 charge $r=3$, 
while the coefficient 2 in the second term accounts for different orderings. 
Each term is the product of the modular ambiguities $\hh_{r_i}$ of the constituents (with $\hh_1=h_1$), 
times an anomalous coefficient, in agreement with \eqref{exp-hg}.
This structure is illustrated in Fig.~\ref{fig:trees}.

The functions $G^{(3)}_\mu$ and $\vwgi{3,\mu}$ play the role of the anomalous coefficients and 
are the main ingredients of the construction:
\begin{itemize}
	\item 
	$G^{(3)}=\tfrac12\mathcal T_3[H]$, where $\mathcal T_3$ is the Hecke-like operator defined in 
	\cite{Dabholkar:2012nd,Bouchard:2018pem}, is the mock modular form of optimal growth constructed from Hurwitz class numbers
	\begin{equation}
		\Gi{3}_\mu=\frac12\!\!\sum_{N\in-\mu^2+12\IN}\!\!H(N)\,\q^{N/12}
		+\frac32\,\delta^{(3)}_\mu\!\!\sum_{N\in-(\mu/3)^2+4\IN}\!\!H(N)\,\q^{3N/4};
	\end{equation}
	
	\item 
	$\vwgi{3,\mu}=\eta^9 h^{\IP^2}_{3,\mu}$ is the generating function of
	$SU(3)$ Vafa--Witten invariants on $\mathbb P^2$. It is given explicitly in \cite[\S A]{Manschot:2017xcr}
	and is a depth 2 mock modular form so that $h_{3,\mu}$ has the same property.
\end{itemize}

Finally, if we wish, we can express $\hh_{2,\mu}$ in terms of the generating functions $h_{2,\mu}$ and $H_\mu$, 
which is \eqref{exp-hg} specialized at $r=2$,
\be 
\hh_{2,\mu}=h_{2,\mu}+(-1)^\mu H_{\mu-1}\,h_1^2.
\label{h20} 
\ee

\section{A higher rank version of the wall-crossing theorem}\label{sec:thm}

In this section, we extend Theorem~1 of~\cite[App.~A]{Alexandrov:2023ltz} which provides a wall-crossing relation 
between PT and MSW invariants. While in \cite{Alexandrov:2023ltz} only MSW invariants of D4-brane charge $r\le 2$
were allowed, our generalization allows for arbitrary D4 charge $r$ and, in addition, extends the range of validity of the theorem. 
Its proof as well as the proofs of other propositions are relegated to Appendix~\ref{app:proof}. 
We also show how the theorem can be used to compute MSW invariants and discuss restrictions of this approach.

\subsection{Tilt stability and wall-crossing}
\label{sec-tilt}

BPS states of type IIA string theory compactified on a CY $X$ are bound states of D-branes, described mathematically by objects of the derived
category of coherent sheaves on $X$. Their charge is the Chern character $\gamma=(\ch_0,\ch_1,\ch_2,\ch_3)$, whose components are
the D6, D4, D2 and D0 charges. The D6 charge $\ch_0$ is called the rank. 
The particular case of rank 0 states was described in Section \ref{sec-genfun}.

Whether a given object describes a BPS state is not an intrinsic property: it depends on stability parameters,
which generalize the K\"ahler moduli of $X$ and parametrize the space of stability conditions~\cite{Douglas:2000ah,Bridgeland:2006bzr},
and a complex-valued function on this space linear in charges known as \emph{central charge}, which encodes the mass of BPS states.
Roughly, an object is stable if none of its subobjects has a larger phase of the central charge, so that it cannot lower its energy by
decaying into its constituents. As the moduli vary, the phases of the constituents move, and on real codimension-one
\emph{walls of marginal stability} they align: on one side of a wall the bound state exists, on the other side it has decayed.
Physically, these are multi-centered black hole configurations whose size diverges as the wall is approached~\cite{Denef:2007vg}.
The BPS indices are therefore piecewise constant, and their jump across a wall is given by the universal wall-crossing formula of
Joyce--Song and Kontsevich--Soibelman~\cite{Joyce:2008pc,Kontsevich:2008fj} in terms of the indices of the constituents.

The full space of stability conditions on a compact Calabi--Yau threefold is not yet under control, but a two-parameter slice of it,
\emph{tilt stability}~\cite{Bayer:2011xb}, is. It is labeled by a point $(b,w)$ in the domain $U=\{w>\tfrac{b^2}2\}$, 
where $b$ plays the role of the $B$-field and $w$ replaces the K\"ahler modulus, 
while the central charge determining the stability condition is given, in terms of the charges
$C_i=\ch_i\cdot H^{3-i}$ (so that $C_0=\kappa\,\ch_0$), by
\be
\label{eq:Zbw}
Z_{b,w}(\gamma)=-C_2+w\,C_0+\mathrm{i}\,\big(C_1-b\,C_0\big).
\ee
It allows us to write down the stability condition explicitly:
an object is called $\nu_{b,w}$-(semi-)stable, or simply (semi-)stable, if its tilt slope
\be
\nu_{b,w}(\gamma)=-\frac{{\rm Re}\,Z_{b,w}(\gamma)}{{\rm Im}\,Z_{b,w}(\gamma)}=\frac{C_2-w\,C_0}{C_1-b\,C_0}
\label{nu-slop}
\ee
is larger than (or equal to) the slopes of all its subobjects.

Three properties make the tilt stability slice particularly useful:
\begin{itemize}
\item 
At large volume, $w\to\infty$, the indices reduce to the familiar ones: rank $-1$ objects, a single anti-D6-brane bound to D2
and D0-branes, are counted for $b>0$ by PT invariants~\cite{Pandharipande:2007kc}, and rank zero objects, D4-D2-D0 bound states, by the MSW
invariants $\bOm_\infty$.

\item 
For a class with $\ch_0\ne0$, set
\be
\label{eq:Pi}
\Pi(\gamma)=\left(\frac{C_1}{C_0}\,,\ \frac{C_2}{C_0}\right).
\ee
Writing $\Pi=(\Pi_b,\Pi_w)$, one has $\nu_{b,w}(\gamma)=(w-\Pi_w(\gamma))/(b-\Pi_b(\gamma))$.
This means that \eqref{nu-slop} is the slope of the line joining $\Pi(\gamma)$ to $(b,w)$.
As a result, all walls for $\gamma$ are segments of straight lines through the single point $\Pi(\gamma)$.
In particular, they are nested and never cross.

\item 
The so-called BMT inequality \cite{Bayer:2011xb}\footnote{The BMT inequality was proven for the quintic threefold~\cite{Li:2018rlj} 
	and a few other Picard rank one CY threefolds~\cite{Koseki:2020stab,Liu:2021stab}. 
	A weaker, $\Gamma$-deformed version has recently been proven for all CY threefolds~\cite{Li:2026frob,Rekuski:2026gbmt}. 
	In fact, for our purposes it is sufficient that
	the BMT inequality holds for integer $b$, which can be shown for $X_{10}$
	using similar methods as for the quintic~\cite{CYCLOPS:inprogress}. 
	Since an object semi-stable at $(b,w)\in U$ remains semi-stable along the whole segment $\ell\cap U$, 
	where $\ell$ is the line through $(b,w)$ and $\Pi(\gamma)$, 
	this ensures the absence of semi-stable objects on all lines through $\Pi(\gamma)$ lying below $\ell_f$ 
	(defined after \eqref{eq:BMT}) 
	that cross at least one vertical line with integer $b$ inside $U$. 
	Only such lines appear in our proofs, and it is in this sense that the absence of semi-stable objects below $\ell_f$ 
	should be understood in what follows.\label{foot-BMT}} 
	states that any $\nu_{b,w}$-semi-stable object of class $\gamma$ must satisfy
\be
\label{eq:BMT}
\big(C_1^2-2C_0C_2\big)\,w+\big(3C_0C_3-C_1C_2\big)\,b+2C_2^2-3C_1C_3\ge0 .
\ee
Since \eqref{eq:BMT} is linear in $(b,w)$, this inequality defines a straight line $\ell_f$ below which
there are no semi-stable objects, i.e. the chamber below this line is empty. 
It is easy to check that $\ell_f$ passes through $\Pi(\gamma)$. 
Thus, it is the lowest line through $\Pi(\gamma)$ that can carry a wall. 
For the rank $-1$ classes $\bfv=(-1,0,\beta,-m)$ considered below,
$(C_0,C_1,C_2,C_3)=(-\kappa,0,Q,-m)$ where $Q=\beta\cdot H$, and $\ell_f$ is the line
\be
\label{eq:lf}
\ell_f:\quad w=-\frac{3m}{2Q}\,b-\frac{Q}{\kappa}\, .
\ee
\end{itemize}

The existence of an empty chamber for a class $\gamma$ suggests the following strategy to compute its generalized DT invariant
at large volume. Start below $\ell_f$ where the index is zero and move up in the $(b,w)$ plane towards the large volume chamber.
On the way, the index will jump every time one meets a wall and thus its value at large volume will be given by the sum of jumps over
all walls in between.
Applying this strategy for rank $-1$ classes satisfying appropriate conditions on charges, one finds that in each jump 
the anti-D6-brane bound state decays into D4-D2-D0 bound states, whose indices are MSW invariants, and an anti-D6-brane bound state with lower
D2-D0 charge. When all indices but one are known, such a relation determines the remaining MSW invariant. This strategy, developed
in~\cite{Feyzbakhsh:2021rcv,Feyzbakhsh:2021nds}, was used in~\cite{Alexandrov:2023zjb,Alexandrov:2023ltz} to compute the MSW invariants with
D4 charge $r\le2$. The difficulty is to classify all walls and evaluate the jumps across them. 
Theorem~\ref{thm:genrank} below does this under explicit conditions on the charges, 
allowing D4-D2-D0 constituents of any D4 charge up to $r$. 
The geometry of relevant walls is shown in Fig.~\ref{fig:tilt-schematic}.

\subsection{Wall-crossing theorem}
\label{sec-theorem}

Before stating the theorem, we introduce several objects that enter its formulation.

\paragraph{Rank $-1$ classes.} 
Let $\bfv=(-1,0,\beta,-m)$ be the class of (the derived dual of) a stable pair.
We denote $Q=\beta\cdot H$ and
\begin{equation}
\label{defxQ}
x=\frac Q\kappa,
\qquad 
\alpha=-\frac{3m}{2Q}\, .
\end{equation}
In terms of these variables, the BMT line $\ell_f$~\eqref{eq:lf} takes the simple form $w=\alpha b-x$
and there are no semi-stable objects of class $\bfv$ below it. 
Walls for $\bfv$ are straight lines passing through $\Pi(\bfv)=(0,-x)$.
To characterize the relevant walls, let 
\be 
\begin{split} 
\bfv'(c)=&\, e^{cH}(-1,0,\beta',-m')
\\
=&\, \(-1, -cH, \bigl(-\tfrac{c^2}{2}+x'\bigr)H^2,-m'+cQ'-\tfrac{\kappa c^3}{6}\),
\end{split}
\label{def-v1c}
\ee
where $c\in \IZ_{\ge 1}$ and $x'=\tfrac{Q'}{\kappa}=\tfrac{\beta'\cdot H}{\kappa}\in\tfrac1\kappa\Z_{\ge0}$.
Multiplication by $e^{cH}$, equivalent to tensoring with the line bundle $\cO(cH)$, performs spectral flow.
The wall corresponding to the decay where $\bfv'(c)$ is one of the constituents, which we denote by $\ell_{c,x'}$, 
passes through $\Pi(\bfv)$ and $\Pi(\bfv'(c))=(c,\tfrac{c^2}2-x')$,
and has slope 
\be 
s_{c,x'}=\frac c2+\frac{x-x'}c\,.
\label{slope-s}
\ee 

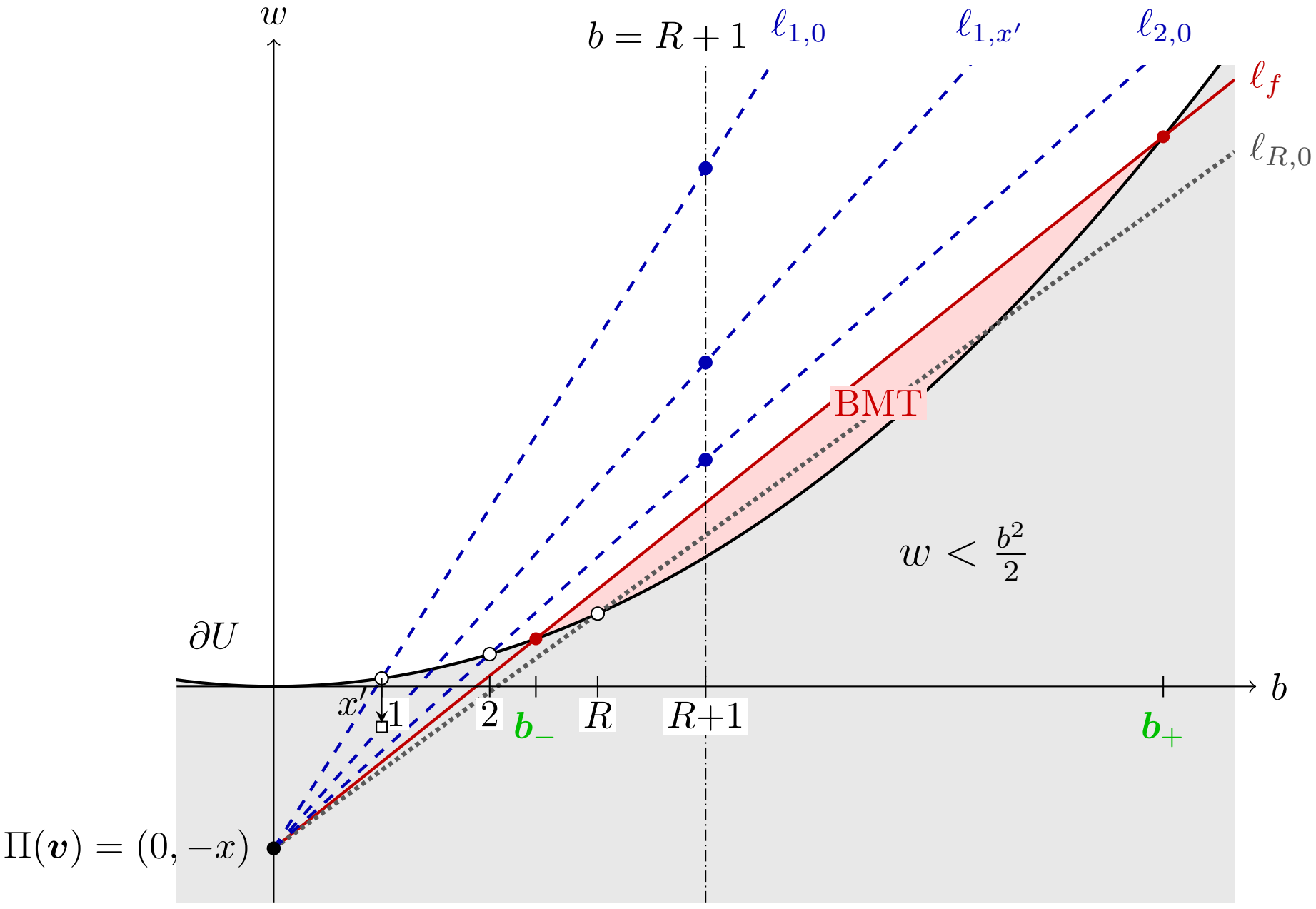
\begin{figure}[ht]
\centering
\begin{tikzpicture}[xscale=1.0, yscale=0.25, every node/.style={font=\small}]
\pgfmathsetmacro{\a}{0.3}
\pgfmathsetmacro{\p}{6}
\pgfmathsetmacro{\al}{3.2}
\pgfmathsetmacro{\yy}{1.8}
\pgfmathsetmacro{\bone}{(\al-sqrt(\al*\al-4*\a*\p))/(2*\a)}
\pgfmathsetmacro{\btwo}{(\al+sqrt(\al*\al-4*\a*\p))/(2*\a)}
\begin{scope}
\clip (-0.9,-8) rectangle (8.9,23);
\fill[gray!18] plot[domain=-1.5:9.5, samples=80] (\x,{\a*\x*\x}) -- (9.5,-9) -- (-1.5,-9) -- cycle;
\fill[red!15] plot[domain=\bone:\btwo, samples=60] (\x,{\a*\x*\x}) -- cycle;
\draw[thick] plot[domain=-1.5:9.5, samples=80] (\x,{\a*\x*\x});
\draw[red!75!black, thick] (0,-\p) -- (8.9,{-\p+8.9*\al});
\draw[gray!70!black, densely dotted, very thick] (0,-\p) -- (8.9,{-\p+8.9*(3*\a+\p/3)});
\foreach \c in {1,2}
  \draw[blue!70!black, dashed, thick] (0,-\p) -- (8.9,{-\p+8.9*(\c*\a+\p/\c)});
\draw[blue!70!black, dashed, thick] (0,-\p) -- (8.9,{-\p+8.9*(\a+\p-\yy)});
\end{scope}
\draw[->] (-0.9,0) -- (9.1,0) node[right] {$b$};
\draw[->] (0,-8) -- (0,24) node[above] {$w$};
\draw[densely dashdotted] (4,-8) -- (4,23);
\node[above] at (3.65,23) {$b=R+1$};
\draw (1,0.4) -- (1,-0.4) node[below right, fill=white, inner sep=1pt] {$1$};
\foreach \t/\l in {2/2, 3/R, 4/R{+}1}
  \draw (\t,0.4) -- (\t,-0.4) node[below, fill=white, inner sep=1pt] {$\l$};
\draw (\bone,0.4) -- (\bone,-0.4) node[green!75!black,below] {$\boldsymbol{b}_-$};
\draw (\btwo,0.4) -- (\btwo,-0.4) node[green!75!black,below] {$\boldsymbol{b}_+$};
\node[circle, fill, inner sep=1.3pt, label={left:$\Pi(\bfv)=(0,-x)$}] at (0,-\p) {};
\foreach \c in {1,2,3}
  \node[circle, draw, fill=white, inner sep=1.2pt] at (\c,{\a*\c*\c}) {};
\node[rectangle, draw, fill=white, inner sep=1.4pt] at (1,{\a-\yy}) {};
\draw[->, >=stealth] (1,{\a}) -- (1,{\a-\yy+0.15}) node[midway, left, inner sep=3pt] {\small $x'$};
\foreach \s in {1,2}
  \node[circle, fill=blue!70!black, inner sep=1.3pt] at (4,{-\p+4*(\s*\a+\p/\s)}) {};
\node[circle, fill=blue!70!black, inner sep=1.3pt] at (4,{-\p+4*(\a+\p-\yy)}) {};
\node[circle, fill=red!75!black, inner sep=1.2pt] at (\bone,{\a*\bone*\bone}) {};
\node[circle, fill=red!75!black, inner sep=1.2pt] at (\btwo,{\a*\btwo*\btwo}) {};
\node[blue!70!black] at (4.87,24.4) {$\ell_{1,0}$};
\node[blue!70!black] at (6.64,24.4) {$\ell_{1,x'}$};
\node[blue!70!black] at (8.26,24.4) {$\ell_{2,0}$};
\node[red!75!black, right] at (8.9,{-\p+8.9*\al}) {$\ell_f$};
\node[gray!60!black, right] at (8.9,{-\p+8.9*(3*\a+\p/3)}) {$\ell_{R,0}$};
\node at (-0.55,1.9) {$\partial U$};
\node[black] at (6.4,5) {\large $w<\frac{b^2}2$};
\node[red!80!black, fill=red!15, inner sep=1pt] at (5.6,{\a*5.6*5.6+1.1}) {BMT};
\end{tikzpicture}
\caption{The $(b,w)$ plane of tilt stability for a rank $-1$ class $\bfv$. Stability conditions are defined above
the parabola $\partial U:w=\tfrac{b^2}2$. 
No semi-stable object of class $\bfv$ exists in the region below $\ell_f$ (in red),
which meets $\partial U$ at $b_-$ and $b_+$, with $b_-<R+1<b_+$ by condition (B).
All walls for $\bfv$ pass through $\Pi(\bfv)$. The wall $\ell_{c,x'}$ passes also through $(c,\tfrac{c^2}2-x')$,  
which belongs to $\partial U$ for $x'=0$ (circles) and lies below it for $x'>0$ (square). 
Contributions to $\PT(\bfv)$ come from a finite set of walls above $\ell_f$ (in blue), which therefore satisfy  $x'\le X_c$. 
All of them cross the line $b=R+1$ inside $U$ (filled dots),
where the jump is evaluated through the recursion~\eqref{eq:rec}. 
Condition (C) ensures that walls with $c=R$ do not contribute: for $X_R<0$ (the case shown)
this is ensured by the fact that $\ell_{R,0}$ (dotted line) lies below $\ell_f$; 
otherwise, for $0\le x'\le X_R$, $\alpha$ must exceed the thresholds $A_{x'}$~\eqref{eq:Ax}.}
\label{fig:tilt-schematic}
\end{figure}

It is convenient to introduce the following quantities related to this geometry (see Fig.~\ref{fig:tilt-schematic}):
\begin{itemize}
\item 
the points where $\ell_f$ meets the parabola $\partial U : w=\tfrac{b^2}2$
\be 
b_\pm=\alpha\pm\sqrt{\alpha^2-2x}.
\label{b12}
\ee 

\item 
the bound for $\ell_{c,x'}$ to lie on or above $\ell_f$ 
\begin{equation}
x'\le X_c=x+\frac{c^2}2-c\alpha;
\label{def-Xc}
\end{equation}

\item
the height of the intersection point of $\ell_{c,x'}$ with the line $b=R+1$, where the integer $R\ge1$ will be fixed below,
after spectral flow by $e^{-cH}$, which sets D4-brane charge to zero,
\be
w_{c,x'}=(R+1-c)\(\frac{x-x'}c-\frac c2\)-x'.
\label{def-wc}
\ee 
\end{itemize}

\paragraph{Weights.} 
Let us consider the decay of $\bfv$ across $\ell_{c,x'}$.
As we will see, besides $\bfv'(c)$ the constituents consist of rank-zero
classes $\bfu_i=(0,r_iH,\beta_i,d_i)$. 
With these data, we associate the weight 
\begin{equation}\label{eq:W}
\cW_{c,x'}(m')=\sum_{k\ge1}\frac{(-1)^{k+1}}{k!}
\!\!\sum_{\substack{(\bfu_1,\dots,\bfu_k)\ :\ \sum r_i=c\\ \sum d_i=-m+m'-cQ'+\kappa c^3/6}}
\prod_{i=1}^k(-1)^{\chi_i}\chi_i\,\bOm_\infty(\bfu_i),
\end{equation}
where $\chi_i=\chi(\bfv,\bfu_i)=r_iQ-d_i-\tfrac{r_ic_2}{12}$ is the Euler pairing of the two classes 
and $\bOm_\infty(\bfu_i)=\bOm_{r_i,\mu_i}(\hq_{0,i})$ is the MSW invariant of class $\bfu_i$.
The sum runs over ordered $k$-tuples of classes $\bfu_i$, which satisfy the following conditions:
\begin{itemize}
\item 
$r_i\ge1$;
 
\item 
$\beta_i\cdot H=\kappa r_i\,s_{c,x'}\in\IZ+\tfrac{\kappa r_i^2}{2}$, where $s_{c,x'}$ is the slope \eqref{slope-s}
and the inclusion is a condition on admissible $r_i$;

\item 
$d_i\le\tfrac{(\beta_i\cdot H)^2}{2\kappa r_i}+\tfrac{\kappa r_i^3}{24}$.
\end{itemize}  
Summing the bounds on $d_i$ and using $\sum r_i^3\le c^3$, one obtains 
$\sum_i d_i\le\tfrac{\kappa c}2s_{c,x'}^2+\tfrac{\kappa c^3}{24}$, so that $\cW_{c,x'}(m')=0$ unless
\begin{equation}\label{eq:m1max}
m'\le M_{c,x'}=m+cQ'+\frac{\kappa c}2\,s_{c,x'}^2-\frac{\kappa c^3}8 .
\end{equation}
Like $X_c$, $s_{c,x'}$ and $w_{c,x'}$, the weight $\cW_{c,x'}(m')$ and the bound $M_{c,x'}$ depend on the charges of $\bfv$.
Therefore, one should keep in mind that, when they are applied to another rank $-1$ class, 
as in Proposition~\ref{prop:rec} below, they refer to the charges of that class.

\paragraph{Lower-level invariants.} 
The presence of a rank $-1$ class among the decay products indicates that the jump across a wall 
involves the generalized DT invariant of this class evaluated at the wall.
Since the wall is not at large volume, in general, the invariant does not coincide with the standard PT invariant.
For a generic rank $-1$ class $\bfv$ as above\footnote{Here and in Proposition~\ref{prop:rec}, $\bfv$ is generic 
	and, in particular, the hypotheses of Theorem~\ref{thm:genrank} below are not assumed. 
	In practice, the proposition is applied to the classes $\bfv'$~\eqref{def-v1c} 
	and to those appearing at deeper levels of the recursion.}, 
we denote it by $\mathrm{P}^{(b,w)}_{m,\beta}=\bOm_{(b,w)^+}(\bfv)$.
Here and below, $\bOm_{p^+}$ denotes the invariant just above\footnote{This means the value at $(b,w+\epsilon)$
for $\epsilon>0$ small enough that no wall of $\bfv$ separates this point from $p$.} the point $p=(b,w)$,
which matters when $p$ lies on a wall of $\bfv$.
The proposition below allows us to recursively express it, under mild conditions, through PT invariants.
To state the proposition, we again introduce a few useful quantities.
Let us take $b=B\in \IZ_{\ge 1}$, $w\ge B^2/2$ and consider the line going through $\Pi(\bfv)=(0,-x)$ and $(B,w)$.
For our purposes here, it replaces the line $\ell_f$. 
Its slope is given by $\sigma=(w+x)/B$ and, in analogy with \eqref{def-Xc} and \eqref{def-wc}, we define 
\begin{equation}\label{eq:Ypwpp}
X^\sigma_c=x+\frac{c^2}2-c\sigma,
\qquad 
w^B_{c,x'}=(B-c)\Big(\frac{x-x'}{c}-\frac{c}2\Big)-x' ,
\end{equation}
so that $X_c=X^\alpha_c$ and $w_{c,x'}=w^{R+1}_{c,x'}$.
In particular, the walls of $\bfv$ passing strictly above $(B,w)$ are the lines $\ell_{c,x'}$ 
with $1\le c\le B-1$ and $0\le x'<X^\sigma_c$.\footnote{The first condition excludes lines that are not real walls.}
With these notations, we have 

\begin{proposition}\label{prop:rec}
Let $B\ge1$ be an integer, $w\ge B^2/2$, and $\bfv=(-1,0,\beta,-m)$ a rank $-1$ class
such that
\begin{equation}\label{eq:reccond}
\sigma=\frac{w+x}{B}>\frac32\,\sqrt{x}.
\end{equation}
Then
\begin{equation}\label{eq:rec}
\mathrm{P}^{(B,w)}_{m,\beta}=\PT(Q,m)-\sum_{c=1}^{B-1}\ \sum_{\substack{Q'\in\Z\\ 0\le Q'<\kappa X^\sigma_c}}\ \
\sum_{m'=\lceil N_{B-c,w_B}(Q')\rceil}^{\lfloor M_{c,x'}\rfloor}\cW_{c,x'}(m')\,\mathrm{P}^{(B-c,w_B)}_{m',\beta'},
\end{equation}
where $x'=\tfrac{Q'}{\kappa}=\tfrac{\beta'\cdot H}{\kappa}$, 
$w_B=w^B_{c,x'}$, 
the sum over $m'$ runs over the integers between the two bounds,
the weight $\cW_{c,x'}(m')$ and bound $M_{c,x'}$ are given in~\eqref{eq:W} and~\eqref{eq:m1max}, 
and 
\begin{equation}\label{eq:mmin}
	N_{B,w}(Q)=\max\Big\{-\frac{Q^2}{2\kappa}-\frac{Q}2,\ -\frac{2Q}{3B}\Big(w+\frac{Q}\kappa\Big)\Big\}.
\end{equation}
Furthermore, the rank $-1$ invariants appearing on the r.h.s. satisfy the condition~\eqref{eq:reccond} at their own level, 
so that~\eqref{eq:rec} can be iterated. For $B=1$ the sum is empty and
$\mathrm{P}^{(1,w)}_{m,\beta}=\PT(Q,m)$.
\end{proposition}
To clarify the ingredients of the proposition, we note that
\begin{itemize}
\item 
the condition~\eqref{eq:reccond} is equivalent to the requirement that the points $b^\sigma_\pm$, 
where the line through $\Pi(\bfv)$ and $(B,w)$ crosses $\p U$, satisfy $b^\sigma_+-b^\sigma_->b^\sigma_-$,
which in turn ensures that the decay products have ranks $-1$ and 0 so that each wall is some $\ell_{c,x'}$
(see Lemmas~\ref{lem:geom} and~\ref{lem:factors});
\item 
$N_{B,w}(Q)$ is a lower bound on $m$ for $\mathrm{P}^{(B,w)}_{m,\beta}$ to be non-vanishing, proven in Lemma~\ref{lem:cast}.

\end{itemize}

\paragraph{Main theorem.} 
Finally, we are ready to formulate the main result of this section, which provides
an expression for PT invariants satisfying appropriate conditions on the charges.

\begin{theorem}\label{thm:genrank}
Let $Q>0$, $R=r+1$ and assume that
\begin{itemize}
\item[(A)] $\alpha>\tfrac32\sqrt x$;
\item[(B)] $\alpha>\tfrac x{R+1}+\tfrac{R+1}2$;
\item[(C)] if $X_R\ge0$, then for every $x'\in\frac{1}{\kappa}\IZ$ in the interval $0\le x'\le X_R$, 
\begin{equation}\label{eq:Ax}
\alpha>A_{x'}=\frac{3}{4x}\left(\frac{1}{R}\,(x-x')^2+R(x+x')+x'(x'+1)\right).
\end{equation}
\end{itemize}
Then
\begin{equation}\label{eq:genrank}
\PT(Q,m)=\sum_{c=1}^{r}\ \sum_{\substack{Q'\in\Z\\ 0\le Q'\le\kappa X_c}}\ \
\sum_{m'=\lceil N_{R+1-c,w}(Q')\rceil}^{\lfloor M_{c,x'}\rfloor}\cW_{c,x'}(m')\ \mathrm{P}^{(R+1-c,w)}_{m',\beta'},
\end{equation}
where $x'=\tfrac{Q'}{\kappa}=\tfrac{\beta'\cdot H}{\kappa}$, $w=w_{c,x'}$, $m'$ runs over the integers between the two bounds, 
while $\cW_{c,x'}(m')$ and the bounds on $m'$ 
are defined in~\eqref{eq:W}, \eqref{eq:m1max} and \eqref{eq:mmin}, respectively.
The rank $-1$ invariants on the r.h.s. satisfy the condition~\eqref{eq:reccond}, and are therefore computed by
Proposition~\ref{prop:rec}.
\end{theorem}

Before we continue, let us clarify the meaning of each of the conditions of the theorem:
\begin{itemize}
\item[(A)] 
as a similar condition in Proposition \ref{prop:rec}, ensures that the only walls that contribute
to the PT invariant are $\ell_{c,x'}$
where the decay products are the rank $-1$ class $\bfv'(c)$ \eqref{def-v1c} 
and the rank-zero factor producing the weight $\cW_{c,x'}(m')$;

\item[(B)]
is equivalent to $b_-<R+1<b_+$, which implies that 
i) $\ell_f$ as well as every wall above it crosses the line $b=R+1$ inside $U$,
so that the jump across it can be evaluated there using \eqref{eq:rec},
ii) the only allowed walls have $c\le R$ because for any wall $c\le b_-$; 

\item[(C)]
ensures that walls with $c=R$ do not contribute.
\end{itemize}
In fact, Theorem~\ref{thm:genrank} is nothing but Proposition~\ref{prop:rec} applied at a point $(R+1,w)$ just below $\ell_f$: 
there the condition~\eqref{eq:reccond} reduces to (A), 
the invariant $\mathrm{P}^{(R+1,w)}_{m,\beta}$ vanishes by the BMT bound, 
and the walls crossed above this point are all the walls on or above $\ell_f$.

Note that at fixed $x$, each of the conditions (A)--(C) requires that $\alpha$ is larger than a function of $x$. 
Therefore, their combination can be formulated as a single inequality of the same type.
Explicitly, we have

\begin{proposition}\label{prop:range}
Define the function 
\be
\alpha_r(x)=\max\Big\{\tfrac32\sqrt x,\ \tfrac x{R+1}+\tfrac{R+1}2,\ \cA(x)\Big\},
\qquad
\cA(x)=\max_{k\ge0}\,\min\Big(A_{k/\kappa},\ \tfrac xR+\tfrac R2-\tfrac k{\kappa R}\Big),
\ee
where $A_{x'}$ is given in \eqref{eq:Ax}.
Then the hypotheses (A)--(C) of Theorem~\ref{thm:genrank} hold if and only if $\alpha>\alpha_r(x)$.
Moreover,
\be
\alpha_r(x)=\left\{\begin{array}{ll}
\tfrac x{R+1}+\tfrac{R+1}2,\ & x\le\tfrac{(R+1)^2}4,
\\
\tfrac32\sqrt x,\ & \tfrac{(R+1)^2}4<x<R^2,
\\
\max\Big\{\tfrac x{R+1}+\tfrac{R+1}2,\ \cA(x)\Big\},\ & x\ge R^2.
\end{array}\right.
\ee
\end{proposition}

Note that for all $r$ and $x>R^2$, our function $\alpha_r(x)$ is strictly smaller than the function $f_r(x)$ proposed 
in~\cite{Alexandrov:2023ltz} where the condition $\alpha>f_r(x)$ ensures the existence of 
a formula similar to \eqref{eq:genrank} with the jumps evaluated on the line $b=R$ instead of $b=R+1$
(and proven there for $r=2$ and in~\cite{Alexandrov:2023zjb} for $r=1$).
Thus, choosing the line $b=R+1$ has allowed us to extend the range of validity of 
the wall-crossing formula.\footnote{This observation raises the natural question: 
	can we further improve the theorem by further shifting the evaluation point?
	The answer turns out to be affirmative: one can prove an analogue of Theorem \ref{thm:genrank} where the evaluation point
	is chosen to be $b=\lfloor b_-\rfloor+1$. Because it is charge dependent, the resulting theorem appears to be more complicated.
	Besides, it gives no gain in the range of validity up to $r=6$. Due to these reasons, we refrain
	from giving it here and hope that it will become useful when our understanding reaches large D4-brane charges.
	\label{foot-newTh}}
A detailed comparison, including smaller values of $x$, is given in Appendix~\ref{app:compare}.

\medskip

For the purpose of computing MSW invariants (see Section \ref{sec:sflow}), 
it is important to combine Theorem \ref{thm:genrank} with the following

\begin{corollary}\label{cor:iso}
	If in addition to conditions (A)--(C) (or, equivalently, $\alpha>\alpha_r(x)$)
	\be 
	\alpha\le\frac xr+\frac r2\,, 
	\label{cond-alpha}
	\ee
	the term $(c,Q',m',k)=(r,0,0,1)$ of \eqref{eq:genrank} isolates 
	the contribution 
	\be 
	(-1)^{\chi_*}\chi_*
	\bOm_\infty(\bfu_*)
	\label{mainterm}
	\ee  
	with
	\be
	\begin{split}  
		\bfu_* &=\(0,rH,\beta+\frac{r^2}2H^2,-m+\frac{\kappa r^3}6\),
		\\
		\chi_*& =m+rQ-\frac{\kappa r^3}6-\frac{r\,c_2}{12}.
	\end{split} 
	\ee  
All other rank 0 classes appearing in \eqref{eq:genrank}, including those that arise from the expansion of the lower-level invariants 
by Proposition~\ref{prop:rec}, have either D4 charge smaller than $r$, or D4 charge $r$ and D2 charge smaller than that of $\bfu_*$.
\end{corollary}

\paragraph{Weakened conditions.} 
The validity range of Theorem \ref{thm:genrank} can be extended by weakening the conditions (A) and (C). 
One of the reasons for this to be possible is that the bound \eqref{eq:m1max} can be improved.
Indeed, summing the bounds on D0 charges $d_i$ as in the derivation of~\eqref{eq:m1max}, but keeping $\sum_ir_i^3$, shows that 
this inequality can be replaced by
\begin{equation}\label{eq:m1maxp}
m'\le M'_{c,x'}=m+cQ'+\frac{\kappa c}2\,s_{c,x'}^2+\frac\kappa{24}\sum_ir_i^3-\frac{\kappa c^3}6 .
\end{equation}
This bound coincides with $M_{c,x'}$ for the trivial partition $r_1=c$ and is stronger for all other partitions.
In the following, for a wall $\ell_{c,x'}$, we call a partition $c=\sum_ir_i$ \emph{admissible} 
if it is the set of D4 charges of rank 0 classes $\bfu_i$ 
appearing in a term in~\eqref{eq:W}, i.e.\ if $\kappa r_is_{c,x'}\in\Z+\tfrac{\kappa r_i^2}2$ for all $i$.
In Appendix~\ref{app:refined}, we prove

\begin{proposition}\label{lem:refined}
Assume condition (B) of Theorem~\ref{thm:genrank}, and replace (A) and (C) by:
\begin{itemize}
\item[(A$'$)]
for every $n\in \IZ_{\ge 1}$ satisfying $\alpha^2\le\tfrac{(2n+1)^2}{2n(n+1)}\,x$ there is no integer in the interval
\be
\[nb_+,\,(1+n)b_-\]=
\[n\(\alpha+\sqrt{\alpha^2-2x}\),\,(1+n)\(\alpha-\sqrt{\alpha^2-2x}\)\];
\ee 

\item[(C$'$)] 
for every $x'\in\tfrac1\kappa\Z$ with $0\le x'\le X_R$ and every admissible partition of $R$: 
\be
\begin{split}
\mbox{if $x'>0$, then}\quad &
-\frac{3M'_{R,x'}}{2\kappa x'}>s_{R,x'}-R,
\\
\mbox{if $x'=0$, then} \quad &  \begin{array}{l} M'_{R,0}<0, 
	\\
	 \mbox{or the partition is trivial ($k=1$) and } \bOm_\infty(\bfu_1)=0.
	 \end{array}	
\end{split}
\ee 

\end{itemize}
Then \eqref{eq:genrank} holds, and
Corollary~\ref{cor:iso} applies under the same condition $\alpha\le\tfrac xr+\tfrac r2$.
\end{proposition}

\subsection{Spectral flow and solution for MSW invariants}
\label{sec:sflow}

Let us summarize how the above results determine the MSW invariants of D4 charge $r$. 
Suppose that we already know the generating functions $h_{r'}$ with $r'<r$
as well as the PT invariants up to some degree, which is usually achieved by means of 
direct integration of the topological string producing GV invariants \cite{Yamaguchi:2004bt,Huang:2006hq} 
and then applying the GV/PT relation expressed by the MNOP formula \cite{Maulik:2003rzb,Maulik:2004txy,Pandharipande:2012re}.
Consider a PT invariant
$\PT(Q,m)$ satisfying the conditions of Theorem~\ref{thm:genrank} (or of Proposition~\ref{lem:refined}) together with
\eqref{cond-alpha}. The r.h.s. of~\eqref{eq:genrank} then involves three types of topological invariants:
\begin{itemize}
\item
the lower-level invariants $\mathrm{P}^{(R+1-c,w_{c,x'})}_{m',\beta'}$, which are expressed by Proposition~\ref{prop:rec} 
through PT invariants of degrees smaller than $Q$;
\item
the MSW invariants $\bOm_\infty(\bfu_i)$ of D4 charge $r_i<r$, which are given by $h_{r_i}$;
\item
the MSW invariants $\bOm_\infty(\bfu_i)$ of D4 charge $r$. 
\end{itemize}
By Corollary~\ref{cor:iso}, one contribution of the third type gives the term \eqref{mainterm},
whereas all others of this type, including those coming from the lower-level invariants, 
involve MSW invariants of smaller D2-charges, which in turn can be singled out by
analyzing PT invariants of lower degrees.
Therefore, if $\chi_*\neq0$ and the charge-$r$ indices singled out by relations of lower degrees have already been found,
\eqref{eq:genrank} can be solved for $\bOm_\infty(\bfu_*)=\bOm_{r,\mu}(\hq_0)$ where, by the definitions of Section~\ref{sec-genfun},
\begin{equation}\label{eq:ustar-charges}
\mu= -Q\!\!\pmod{\kappa r},
\qquad
\hq_0=\hq_0^{\max}-\Delta,
\qquad 
\Delta=m+\frac{Q^2}{2\kappa r}+\frac{rQ}2\, .
\end{equation}
Processing the relations in order of increasing $Q$, each of them
thus determines at most one new MSW invariant of D4 charge $r$.

However, the reach of Theorem~\ref{thm:genrank} depends crucially on $r$. 
Typically, the conditions of Theorem~\ref{thm:genrank} do not hold for small values of $Q$.
Therefore, to find MSW invariants appearing in the generating function $h_{r}$, 
one has to apply the spectral flow transformation to increase D2-brane charge until all conditions are satisfied.
However, it turns out that this simple scenario works only for $r\le 6$. 
To make the problem manifest, let us express $\alpha$ that can be reached by spectral flow 
through $x$ and the spectral flow invariant $\Delta\ge 0$.
From \eqref{eq:ustar-charges}, it follows that
\begin{equation}\label{eq:alphaflow}
	\alpha=\frac{3x}{4r}+\frac{3r}4-\frac{3\Delta}{2\kappa x}\,.
\end{equation}
For large $x$, this value satisfies (A) and, for $r\le 11$, 
also (C)\footnote{Substituting \eqref{eq:alphaflow} into \eqref{def-Xc}, one finds 
		$X_R=\frac{r-3}{4r}\,x-\frac{(r+1)(r-2)}4+O(x^{-1})$, which is negative at large $x$ for $r\le3$, 
		so that (C) is vacuous in this case. For $r\ge4$, one has $\alpha\simeq\frac{3x}{4r}$ at leading order and, 
		setting $x'=tx$ with $0\le t\le\frac{r-3}{4r}$, 
	one finds $A_{x'}\simeq\frac{3x}{2}\big[\frac{(1-t)^2}{2R}+\frac{t^2}{2}\big]$, 
	which is convex in $t$. At $t=0$, $A_0\simeq\frac{3x}{4R}<\alpha$, 
	while at $t=\frac{r-3}{4r}$ the condition $\alpha>A_{x'}$ becomes $\frac{r^2+3r+18}{16r^2}<\frac1r$, 
	i.e.\ $r^2-13r+18<0$, which holds for $2\le r\le 11$. 
	Thus, for $r\ge12$, (C) fails at large $x$, so that in this range 
	the bound on $\Delta$ imposed by (B) is only a necessary condition. \label{foot-condC}}, 
so that the only remaining restriction is (B) (see Proposition~\ref{prop:range} for the precise bound). 
Combined with \eqref{eq:alphaflow}, it reads
\begin{equation}
\frac{(6-r)\,x}{4r(r+2)}+\frac{r-4}4-\frac{3\Delta}{2\kappa x}>0 .
\label{cond-xD}
\end{equation}
\begin{itemize}
	\item 
	For $r\le 6$, the condition can always be satisfied for $x$ large enough. 
	The case $r=6$ is a threshold where \eqref{cond-xD} reduces to $x>3\Delta/\kappa$. 
	Thus, every index $\Om_{r,\mu}(\hq_0)$ with $r\le 6$, polar or not, is determined 
	by wall-crossing for all sufficiently large $Q$ in its spectral-flow orbit. 
	However, the required degree and genus of the GV invariants grow quickly with $r$ and $\Delta$. 
	
	\item 
	For $r\ge7$, the new phenomenon is that the condition fails for large $x$. 
	One finds only a finite window of $x$ in which one obtains relations for MSW invariants of charge $r$. 
	Furthermore, this window is non-empty only if
	$\Delta<\kappa\,\tfrac{r(r+2)(r-4)^2}{24(r-6)}$ ($=\tfrac{189}8\kappa$ for $r=7$).
	Thus, only finitely many coefficients of $h_{r}$, close to the most polar one, 
	can be reached by this method.\footnote{Using the theorem mentioned in footnote \ref{foot-newTh}, 
		one can actually evade this restriction as long as $r\le 11$. The point is that condition (B) inducing it turns out to hold automatically
		in that generalization. However, an analogue of condition (C) is still restrictive, and 
		for $r\ge 12$ it fails to be satisfied along every spectral flow orbit for sufficiently large $Q$, 
		exactly as in footnote \ref{foot-condC}.}
\end{itemize}

\section{Decantic and its generating functions}\label{sec:X10}

Let us now specialize our discussion to the decantic threefold $X_{10}$.
This is a smooth degree-10 hypersurface in the weighted projective space $\IP_{11125}$. It has 
$\kappa=1$, $c_2=34$ and $\chi(X)=-288$.
Below we summarize what is known about its MSW invariants for different D4-brane charges.

\begin{itemize} 

\item {\bf Abelian MSW invariants}\label{sec:h1}

For one unit of D4-brane charge, the generating function $h_1$ of MSW invariants was first found in \cite{VanHerck:2009ww}
and later confirmed in \cite{Alexandrov:2023zjb}. 
It is a weakly holomorphic modular form constructed from the Dedekind eta functions and two Eisenstein series, $E_4$ and $E_6$,
\begin{equation}\label{eq:h1}
	h_1=\frac{203E_4^4+445E_4E_6^2}{216\,\eta^{35}}=\q^{-\frac{35}{24}}\big(\underline{3-575\q}+271955\q^2+206406410\q^3+\cdots\big).
\end{equation}
Here and below, we underline the polar terms.

\item {\bf Rank-two MSW invariants}\label{sec:h2}

For two units of D4-brane charge, $h_{2,\mu}$ ($\mu=0,1$) was determined in~\cite{Alexandrov:2023ltz} 
from its seven polar terms computed by wall-crossing
\begin{equation}
	\begin{split}
		h_{2,0}&=\q^{-\frac{19}6}\big(\underline{7-1728\q+203778\q^2-13717632\q^3}+\cdots\big),\\
		h_{2,1}&=\q^{-\frac{35}{12}}\big(\underline{-\tfrac{21}4+1430\q-\tfrac{4344943}4\q^2}+208065204\q^3+\cdots\big).
	\end{split}
\end{equation}
It is a mock modular form of depth one whose anomalous part can be represented by the generating function 
of Hurwitz class numbers $H_\mu$ \eqref{Hmu},
\begin{equation}\label{eq:h1h2}
	h_{2,\mu}=\hh_{2,\mu}+(-1)^{\mu+1}H_{\mu+1}\,h_1^2.
\end{equation}
The weakly holomorphic modular form $\hh_{2,\mu}$ was found to be 
\bea
	\hh_{2,\mu}&=&\frac1{\eta^{100}}\biggl[\Bigl({-}\tfrac{769025}{15479341056}\,E_6^8-\tfrac{30563765}{23219011584}\,E_4^3E_6^6
	-\tfrac{252347}{967458816}\,E_4^6E_6^4
	\nn\\
	&& +\tfrac{11691623}{7739670528}\,E_4^9E_6^2+\tfrac{5397523}{46438023168}\,E_4^{12}\Bigr)\ths{1}_\mu
	\label{eq:h2hat}\\
	&&+\Bigl(\tfrac{5204075}{1934917632}\,E_4E_6^7+\tfrac{6732085}{644972544}\,E_4^4E_6^5-\tfrac{4858069}{644972544}\,E_4^7E_6^3
	-\tfrac{10826123}{1934917632}\,E_4^{10}E_6\Bigr)D\ths{1}_\mu\biggr],
	\nn
\eea
where $\ths{1}_\mu$ was defined in \eqref{deftheta-kap} and $D=\q\partial_\q-\tfrac1{24}E_2$ 
is the Serre derivative on modular forms of weight $\tfrac12$.

\item {\bf Rank-three MSW invariants}\label{sec:h3}

For $r=3$, the
residue classes are $\mu\in\{0,\pm1\}$, so the generating function $h_{3,\mu}$ has again only two independent components.
It has 11 polar terms:
\begin{equation}\label{eq:polarlist}
	\mu=0:\ \hq_0\in\left\{\tfrac{43}8,\tfrac{35}8,\tfrac{27}8,\tfrac{19}8,\tfrac{11}8,\tfrac38\right\},
	\qquad
	\mu=\pm1:\ \hq_0\in\left\{\tfrac{113}{24},\tfrac{89}{24},\tfrac{65}{24},\tfrac{41}{24},\tfrac{17}{24}\right\}.
\end{equation}
For $\mu=0$ and $\hq_0\in\tfrac{35}8+3\Z$, the charge is a multiple of a primitive
D4-D2-D0 charge, and the integer DT invariant is related to the rational
DT invariant by the multicover formula 
\be 
\Om_{3,0}(\hq_0)=\bOm_{3,0}(\hq_0)-\tfrac19\Om_1(\tfrac{\hq_0}3).
\label{connvertint3}
\ee

As a consequence of the modular anomaly equation, $h_{3,\mu}$ must take the form \eqref{eq:h3AB}.
The only unknown ingredient in this formula is the weakly holomorphic modular form $\hh_{3,\mu}$.
To find this function, we first determine its general form allowed by modularity.
To this end, let us introduce the weight $\tfrac32$ theta series
\begin{equation}
	\vartheta_\mu=-i\!\!\sum_{n\in\Z+\frac32+\frac\mu3}\!\!e^{9\pi in}\,n\,\q^{3n^2/2}
\end{equation}
such that
\be 
\vartheta_0=\eta(3\tau)^3,
\qquad
\vartheta_{\pm1}=-\frac{1}{6}\,\q^{\frac{1}{24}}\(1+5\q-7\q^2-11\q^5+\cdots\).
\ee
Then $\eta^{-138}\vartheta_\mu$ has the multiplier system of $h_{3,\mu}$. 
Therefore, the most general form of $\hh_{3,\mu}$ is given by
\begin{equation}\label{eq:h0}
\hh_{3,\mu}=\eta^{-138}\big(A(E_4,E_6)\,\vartheta_\mu+B(E_4,E_6)\,D\vartheta_\mu\big),
\end{equation}
where the Serre derivative is now $D=\q\partial_\q-\tfrac1{8}E_2$ and $A$, $B$ are polynomials in 
the Eisenstein series of modular weights 66 and 64, respectively.
This implies that they both have 6 free parameters. However, the absence of a term $\q^{-137/24}$, 
which is beyond the Bogomolov bound \eqref{MSWbound}, removes one parameter so that the remaining 11 match the polar terms 
\eqref{eq:polarlist}. This is consistent with the known fact that at $r=3$ on $X_{10}$ modularity does not impose
any relation among the polar coefficients \cite{Alexandrov:2022pgd}.
Computing the polar part of the last two terms in \eqref{eq:h3AB} and subtracting it from the polar part of $h_{3,\mu}$,
one obtains\footnote{To avoid cluttering, we dropped the index $_{3,\mu}$ on $\bOm$ since the argument $\hat q_0$ 
  unambiguously distinguishes them.}
\be
\begin{split}
\hh_{3,0}=&\, \q^{-\frac{43}{8}}\Bigl(\underline{\bOm(\tfrac{43}{8})+\(\bOm(\tfrac{35}{8})+\tfrac{13}{6}\)\q
+\(\bOm(\tfrac{27}{8})-\tfrac{1623}{2}\)\q^2+\(\bOm(\tfrac{19}{8})-\tfrac{4811971}{9}\)\q^3}
\\
&\, \qquad\quad
\underline{+\(\bOm(\tfrac{11}{8})+\tfrac{82659950953}{162}\)\q^4+\(\bOm(\tfrac{3}{8})-\tfrac{11211336495415}{54}\)\q^5}+\cdots\Bigr),
\\
\hh_{3,1}=&\, \q^{-\frac{113}{24}}\Bigl(\underline{\bOm(\tfrac{113}{24})+\(\bOm(\tfrac{89}{24})+\tfrac{69}{2}\)\q
+\(\bOm(\tfrac{65}{24})-\tfrac{30241}{2}\)\q^2}
\\
&\, \qquad\quad
\underline{+\(\bOm(\tfrac{41}{24})+\tfrac{16220397}{2}\)\q^3+\(\bOm(\tfrac{17}{24})+\tfrac{220313459}{3}\)\q^4}
+\cdots\Bigr).
\end{split}
\label{polarh03}
\ee 
Thus, to determine the generating function $h_{3,\mu}$, it remains to find the polar terms \eqref{eq:polarlist},
or any other 11 independent coefficients,
which fix \eqref{polarh03} and hence the remaining free parameters in \eqref{eq:h0}. 
\end{itemize}

The knowledge of the generating functions $h_1$ and $h_{2,\mu}$ provides missing boundary conditions 
for direct integration that allow us to compute GV invariants beyond the maximal genus, given for $X_{10}$ by $g_{\rm max}=50$.
How far one can go depends on the version of the wall-crossing theorem one applies.
Whereas the theorem of \cite{Alexandrov:2023ltz} reaches genus $95$, our Theorem \ref{thm:genrank}
allows us to get all GV invariants up to genus $105$.
The GV/PT relation then gives all PT invariants up to degree $Q=13$ from the GV table alone. 
However, applying the same theorem again, one gets more data! 
In particular, it generates all PT invariants with $Q\le 20$.

\section{Fixing the depth-two mock modular form}\label{sec:fix}

\subsection{Polar terms from wall-crossing}\label{sec:polar}

To find the polar terms of $h_3$, we follow the strategy explained in Section \ref{sec:sflow}:
for each $(\mu,\hq_0)$, we apply spectral flow $\otimes \cO(H)$ until we arrive at charges $(Q,m)$ with
\be 
Q\equiv -\mu \!\!\pmod 3,
\qquad
m=-\hq_0+\frac{35}4-\frac{(2Q+9)^2}{24}\, ,
\label{eq:isolabel}
\ee 
satisfying all conditions of Theorem \ref{thm:genrank} and Corollary~\ref{cor:iso}.
Then \eqref{eq:genrank} expresses $\bOm_{3,\mu}(\hq_0)$ in terms of PT invariants and MSW invariants of lower charges.
If we are lucky and all these invariants turn out to be known, the MSW invariant of interest can be computed. 
Importantly, for $\mu=\pm 1$ representing the same MSW invariant, we get different spectral flow orbits and {\it a priori}
independent wall-crossing relations.

We apply this strategy taking as the known data the PT invariants up to degree 20 and the MSW invariants of D4 charge 1 and 2
generated by \eqref{eq:h1} and \eqref{eq:h1h2}, respectively.
In this way, Corollary~\ref{cor:iso} allows us to determine ten of the eleven polar terms (see Table~\ref{tab:polar}).

\begin{table}[h]
\centering\footnotesize
\renewcommand{\arraystretch}{1.15}
\begin{tabular}{|c|c|c|c|c|*{1}{>{\centering\arraybackslash}p{4cm}|}}
\hline
$\mu$ & $\hq_0$ & $\bOm_{3,\mu}$ & $\Om_{3,\mu}$ & from & checks \\  \hline
0 & $\tfrac{43}8$ & $13$ & $13$ & $\PT(12,-42)$ & $\PT(15,-60)$, $\PT(18,-81)$\\
0 & $\tfrac{35}8$ & $-\tfrac{10313}3$ & $-3438$ & $\PT(15,-59)$ & $\PT(18,-80)$, $\PT(21,-104)$\\
0 & $\tfrac{27}8$ & $441436$ & $441436$ & $\PT(18,-79)$ & $\PT(21,-103)$\\
0 & $\tfrac{19}8$ & $-31770938$ & $-31770938$ & $\PT(18,-78)^*$ & $\PT(21,-102)$\\
0 & $\tfrac{11}8$ & $\tfrac{5638620565}9$ & $626513460$ & $\PT(18,-77)^*$ & $\PT(21,-101)^*$\\
0 & $\tfrac{3}8$ & $248116927923$ & $248116927923$ & $\PT(21,-100)^*$ & ---\\\hline
1 & $\tfrac{113}{24}$ & $33$ & $33$ & $\PT(13,-47)$ & $\PT(14,-53)$, $\PT(16,-66)$, $\PT(17,-73)$, $\PT(19,-88)$, $\PT(20,-96)$\\
1 & $\tfrac{89}{24}$ & $-11500$ & $-11500$ & $\PT(16,-65)$ & $\PT(17,-72)$, $\PT(19,-87)$, $\PT(20,-95)$\\
1 & $\tfrac{65}{24}$ & $3922539$ & $3922539$ & $\PT(17,-71)$ & $\PT(19,-86)$, $\PT(20,-94)$\\
1 & $\tfrac{41}{24}$ & $-706393619$ & $-706393619$ & $\PT(19,-85)^*$ & $\PT(20,-93)^*$\\
1 & $\tfrac{17}{24}$ & $2725058408$ & $2725058408$ & $\PT(19,-84)^*$  & $\PT(20,-92)^*$\\
\hline
\end{tabular}
\caption{Polar terms of $h_3$ on $X_{10}$ from Theorem~\ref{thm:genrank} 
	and Corollary~\ref{cor:iso} with $r=3$, given the GV invariants to genus 105. 
	The last column shows the origin of additional relations generated by the same orbit or the conjugate one,
	which provide consistency checks. 
	The star indicates entries which lie outside the range $\alpha>f_3(x)$ expected in 
\cite[\S3.3]{Alexandrov:2023ltz} but inside the range $\alpha>\alpha_3(x)$ of Proposition~\ref{prop:range} 
(see Appendix~\ref{app:compare}). 
The multi-cover contributions to $\Om_{3,0}(\tfrac{35}{8})$ and $\Om_{3,0}(\tfrac{11}{8})$
are $\tfrac19\Om_1(\tfrac{35}{24})=\tfrac13$ and $\tfrac19\Om_1(\tfrac{11}{24})=-\tfrac{575}9$, 
respectively. }\label{tab:polar}
\end{table}

The most polar term is $\Om_{3,0}(\tfrac{43}8)=(-1)^{\chi(\cO(3H))-1}\chi(\cO(3H))=13$, as expected for a D4-brane wrapped on a divisor $3H$. 
Its knowledge allows us to determine $\PT(21,-105)$ by applying Theorem~\ref{thm:genrank} with $r=3$.
In turn, using the GV/PT relation, this fixes $\GV_{21}^{(106)}$. This was the only unknown GV invariant at degree 21:
GV invariants with $g\le105$ are already in our table, 
while those with $g\ge107$ follow from Theorem~\ref{thm:genrank} with $r\le2$, as for lower degrees. 
As a result, we get access to all PT invariants with $Q=21$ as well.
This turns out to be the key for finding the last polar term $\Om_{3,0}(\tfrac38)$ because 
Theorem~\ref{thm:genrank} provides its relation to $\PT(21,-100)$ and $\Om_{3,1}(\tfrac{113}{24})$.
Since the two latter invariants have just been found, one obtains 
\begin{equation}\label{eq:t}
\Om_{3,0}(\tfrac38)=248116927923\, .
\end{equation}

Thus, all eleven polar terms of $h_3$ follow from wall-crossing and the GV invariants obtained by direct integration.
Similar relations provided by Theorem~\ref{thm:genrank} at degree 20 and 21 also determine three non-polar coefficients, 
which we use as tests of modularity in Section~\ref{sec:t}.

\subsection{The mock modular form}\label{sec:oneparam}

Substituting the found polar terms of $h_3$ into \eqref{polarh03}, one obtains the polar terms of the holomorphic modular ambiguity
$\hh_3$ which fix it completely.
It has the form \eqref{eq:h0} where 
\begin{equation}\label{eq:ABt}
	\begin{aligned}
		A={}&\tfrac{581018549075}{722204136308736}\,E_6^{11}+\tfrac{72740579073955}{722204136308736}\,E_4^3E_6^9
		+\tfrac{35089748385787}{40122452017152}\,E_4^6E_6^7\\
		&+\tfrac{564322740655871}{361102068154368}\,E_4^9E_6^5+\tfrac{477824616758759}{722204136308736}\,E_4^{12}E_6^3
		+\tfrac{11918758788565}{240734712102912}\,E_4^{15}E_6,\\
		B={}&\tfrac{14956407287825}{240734712102912}\,E_4E_6^{10}+\tfrac{701661937187035}{240734712102912}\,E_4^4E_6^8
		+\tfrac{203096614573165}{13374150672384}\,E_4^7E_6^6\\
		&+\tfrac{2021549862499739}{120367356051456}\,E_4^{10}E_6^4+\tfrac{950206118250197}{240734712102912}\,E_4^{13}E_6^2
		+\tfrac{7663507324021}{80244904034304}\,E_4^{16}.
	\end{aligned}
\end{equation}
Together with the solution \eqref{eq:h3AB} of the modular anomaly, this completes the determination of $h_3$.
The first non-polar coefficients of the generating function $\hint_3$ of integer MSW invariants,
which follow from the rule \eqref{connvertint3},
are given by
\begin{center}\footnotesize
	\renewcommand{\arraystretch}{1.12}
	\begin{tabular}{|r|l||r|l|}
		\hline
		\multicolumn{2}{|c||}{$\mu=0$} & \multicolumn{2}{c|}{$\mu=\pm1$}\\\hline
		$\hq_0$ & $\Om_3(\hq_0)$ & $\hq_0$ & $\Om_3(\hq_0)$\\\hline
		$-\tfrac58$ & $-691524467182153$ & $-\tfrac7{24}$ & $17303247371173$\\
		$-\tfrac{13}8$ & $175170240663489972^\dagger$ & $-\tfrac{31}{24}$ & $2553852683969084$\\
		$-\tfrac{21}8$ & $-4490404974457980000$ & $-\tfrac{55}{24}$ & $-18196030785547886491$\\
		$-\tfrac{29}8$ & $1486847837081950124095214$ & $-\tfrac{79}{24}$ & $38824302396648329565210$\\
		$-\tfrac{37}8$ & $2792040412670761848040079037^\dagger$ & $-\tfrac{103}{24}$ & $229621681812656381318688674$\\
		$-\tfrac{45}8$ & $1678209698638444637494829716506$ & $-\tfrac{127}{24}$ & $197414837404637101743226533869$\\
		$-\tfrac{53}8$ & $530213739551335441893142633867858$ & $-\tfrac{151}{24}$ & $77524787941903552333412605958573$\\
		$-\tfrac{61}8$ & $106678653904766501025250055994814158^\dagger$ & $-\tfrac{175}{24}$ & $18212787302624118798148179965309287$\\
		\hline
	\end{tabular}
\end{center}
where $^\dagger$ marks where the rule was applied.
The fact that all coefficients indeed turn out to be integers provides a non-trivial consistency check of the whole construction.

It is useful to note that already the ten polar terms obtained from relations of degree $Q\le19$ 
fix the polynomials in \eqref{eq:h0} up to the addition of $a\,\eta^{120}E_6$ to $A$ and $12a\,\eta^{120}E_4$ to $B$, 
where $\eta^{24}=(E_4^3-E_6^2)/1728$ is a cusp form.
The contribution of these terms to $h_3$ is $a\,\eta^{-18}\big(E_6\vartheta_\mu+12E_4D\vartheta_\mu\big)$
and it has a single polar term $\q^{-3/8}$ in the sector $\mu=0$.
Hence it is the last polar term \eqref{eq:t} that fixes $a$, and 
before fixing this parameter, the ten polar terms determine every other coefficient of $h_3$ as a linear function of $\Om_{3,0}(\tfrac38)$, 
for example,
\begin{equation}\label{eq:linear}
\begin{split}
\Om_{3,1}(-\tfrac7{24})&=27\,\Om_{3,0}(\tfrac38)+10604090317252,
\\
\bOm_{3,0}(-\tfrac58)&=81\,\Om_{3,0}(\tfrac38)-711621938343916.
\end{split}
\end{equation}

\subsection{Consistency checks}\label{sec:t}

Once the generating function $h_3$ has been fixed, every further relation produced by 
Theorem~\ref{thm:genrank} or Proposition~\ref{lem:refined}
which singles out one of its coefficients provides a consistency check on the resulting function.

\paragraph{Tests from Theorem~\ref{thm:genrank}.}
First, the relations whose origin is indicated in the last column of Table~\ref{tab:polar} 
determine the polar terms a second time, with identical values. 

Second, three relations of degree 20 and 21 within the range of Theorem~\ref{thm:genrank} single out non-polar coefficients
(after converting the last one to integer): 
\begin{equation}\label{eq:Om724}
\begin{aligned}
\Om_{3,1}(-\tfrac7{24})&=17303247371173 &&\text{from }\PT(20,-91),
\\
\Om_{3,0}(-\tfrac58)&=-691524467182153 &&\text{from }\PT(21,-99),
\\
\Om_{3,0}(-\tfrac{13}8)&=175170240663489972 &&\text{from }\PT(21,-98).
\end{aligned}
\end{equation}
The first one needs only PT invariants of degree $Q\le20$, while
the other two those of degree 21 discussed in Section~\ref{sec:polar}. 
Besides, they involve the polar terms $\Om_{3,1}(\tfrac{113}{24})$, $\Om_{3,1}(\tfrac{89}{24})$ and $\Om_{3,1}(\tfrac{65}{24})$,
which are already known. 
The three values coincide with the expansion of $\hint_3$ given in Section~\ref{sec:oneparam}. 
In particular, the first two are consistent with the two relations \eqref{eq:linear} and \eqref{eq:t}.

Third, we can get new relations by applying Theorem~\ref{thm:genrank} with $r=4$ provided 
MSW invariants with $r=4$ either do not appear or turn out to be known due to some additional reasons.
For $Q\le21$, the relations of this kind in which no $\bOm_{4,\mu}$ appears are identical to the relations 
produced at $r=3$ with the same charges, so they give nothing new. 
However, in the same range there are three relations that contain a single index of D4 charge four which can be found by other means:
$\Om_{4,\pm1}(\tfrac{197}{24})=0$ by Theorem~4 of~\cite{Alexandrov:2023zjb}, and the most polar term
$\Om_{4,0}(\tfrac{25}3)=(-1)^{\chi(\cO(4H))-1}\chi(\cO(4H))=-22$.\footnote{One has $\bOm_{4,0}(\tfrac{25}3)=\Om_{4,0}(\tfrac{25}3)$
	because, even if the class is twice an $r=2$ class, for the latter $\hq_0=\tfrac{25}6$ exceeds $\hq_0^{\max}=\tfrac{19}6$.}
These relations are genuinely new because the corresponding charges violate (C) for $r=3$, but satisfy this condition
for $r=4$. 
One of them reproduces $\Om_{3,1}(-\tfrac7{24})$ already found in \eqref{eq:Om724}, but now from the sector $\mu=-1$,
whereas the other two give new non-polar coefficients, all in agreement with the expansion of $\hint_3$,
\begin{equation}\label{eq:Omr4}
\begin{aligned}
\Om_{3,1}(-\tfrac{31}{24})&=2553852683969084 &&\text{from }\PT(20,-90),
\\
\Om_{3,0}(-\tfrac{21}8)&=-4490404974457980000 &&\text{from }\PT(21,-97).
\end{aligned}
\end{equation}

\paragraph{Tests from Proposition~\ref{lem:refined}.}
It turns out that in some cases the refined conditions of Proposition~\ref{lem:refined} allow us 
to consider an element in a spectral flow orbit that has smaller charges than required by Theorem~\ref{thm:genrank}.
In this way, we can get a few more relations between the invariants.

\begin{proposition}\label{prop:extended}
On $X_{10}$, the three relations generated by $\PT(18,-76)$, $\PT(19,-83)$ and $\PT(21,-97)$ with $r=3$ 
violate (A) or (C) but satisfy the conditions of Proposition~\ref{lem:refined} and thus determine
\begin{equation}\label{eq:Om3prop}
\begin{aligned}
\Om_{3,0}(\tfrac38)&=248116927923&&\text{from }\PT(18,-76),\\
\Om_{3,1}(-\tfrac7{24})&=17303247371173&&\text{from }\PT(19,-83),\\
\Om_{3,0}(-\tfrac{21}8)&=-4490404974457980000&&\text{from }\PT(21,-97).
\end{aligned}
\end{equation}
\end{proposition}
\begin{table}[h]
\centering\footnotesize
\renewcommand{\arraystretch}{1.6}
\begin{tabular}{|c|c|p{10cm}|c|}
\hline
relation & violated & why the walls with $c=4$ carry no jump & gives\\\hline
$\PT(18,-76)$ & (A), (C) & (A$'$): $[b_+,2b_-]=[8.361,8.611]$ contains no integer and $b_+/b_-=1.94>\tfrac32$; $\ell_{4,0}$: 
trivial partition $\Om_{4,2}(\tfrac{47}6)=0$, partitions $3+1$, $2+2$, $2+1+1$, $1+1+1+1$ 
excluded by the bound on D0 charge & $\Om_{3,0}(\tfrac38)$
\\\hline
$\PT(19,-83)$ & (C) & $\ell_{4,0}$: only the trivial partition is admissible, $\Om_{4,1}(\tfrac{197}{24})=0$ & $\Om_{3,1}(-\tfrac7{24})$
\\\hline
$\PT(21,-97)$ & (C) & $\ell_{4,0}$:
$\Om_{4,1}(\tfrac{197}{24})=0$; $\ell_{4,1}$: $\alpha'\ge4.5>3$ & $\Om_{3,0}(-\tfrac{21}8)$
\\
\hline
\end{tabular}
\caption{Relations of Proposition~\ref{prop:extended}. 
In each case (B) holds ($b_-<5<b_+$), and (A) holds except the first case. On the wall
$\ell_{4,1}$, $\alpha'$ is the minimum over admissible partitions of the l.h.s. $-3M'_{4,1}/(2\kappa)$ of (C$'$) with $x'=1$,
while its r.h.s. is $s_{4,1}-4=3$. 
The indices $\Om_{4,2}(\tfrac{47}6)$ and $\Om_{4,1}(\tfrac{197}{24})$ vanish by Theorem~4 of~\cite{Alexandrov:2023zjb}, 
so that no wall with $c=4$ contributes.}\label{tab:extended}
\end{table}
\begin{proof}
The conditions of Proposition~\ref{lem:refined} are verified by enumerating 
all admissible partitions on the walls with $c=4$, and those of the recursion \eqref{eq:rec} likewise. 
We detail the cases of $\PT(19,-83)$ and  $\PT(18,-76)$. The case of $\PT(21,-97)$ is analyzed similarly (see Table~\ref{tab:extended}).

For $\PT(19,-83)$, we have $x=19$, $\alpha=\tfrac{249}{38}$, $R=4$. (A) holds ($6.5526>6.5383$), and so does (B)
($b_-=4.331<5<b_+$). Since $X_4=\tfrac{15}{19}<1$, the only wall with $c=4$ is $\ell_{4,0}$, which goes through $\Pi(\bfv)=(0,-19)$ and
$\Pi(\cO(4H))=(4,8)\in\partial U$ and has slope $\tfrac{27}4$. 
There $\beta_i\cdot H=\tfrac{27}4r_i$ lies in $\Z+\tfrac{\kappa r_i^2}2$ only for $r_i=4$,
so the only partition is the trivial one with
$\bfu_1=\bfv-[\cO(4H)[1]]=(0,4H,27H^2,\tfrac{281}3)$. For this class $\hq_0=\tfrac{197}{24}=\hq_0^{\max}(4)-\tfrac18$, $\mu=\pm1$, and
$\chi_1=-29$. Its index $\Om_{4,\pm1}(\tfrac{197}{24})$ vanishes due to Theorem~4 of~\cite{Alexandrov:2023zjb}, so (C$'$) holds.

For $\PT(18,-76)$, we have $x=18$, $\alpha=\tfrac{19}3<\tfrac32\sqrt{18}$, so (A) fails, 
but $b_\pm=\tfrac{19\pm\sqrt{37}}3$ give $[b_+,2b_-]=[8.361,8.611]$,
which contains no integer, and $n\ge2$ would need $b_+/b_-\le\tfrac32$. So (A$'$) holds. On $\ell_{4,0}$, which has slope $\tfrac{13}2$, 
all partitions of 4 are admissible. 
However, the total D0 charge $d=76+\tfrac{32}3=\tfrac{260}3$ exceeds the sum of the bounds on D0 charges of the constituents for every partition
with at least two parts (e.g.\ $21.17+64.5$ for $1+3$). The trivial partition has $\hq_0=\tfrac{47}6$, $\mu=2$, with vanishing index
again due to Theorem~4 of~\cite{Alexandrov:2023zjb}. 
It is twice the lattice class $\bfu/2=(0,2H,13H^2,\tfrac{130}3)$, 
but the D0 charge of $\bfu/2$ exceeds its bound $\tfrac{169}4+\tfrac13$, 
so $\Om(\bfu/2)=0$ and 
$\bOm_\infty(\bfu)=\Om_{4,2}(\tfrac{47}6)=0$.

In each case Corollary~\ref{cor:iso} applies because $\alpha\le\tfrac x3+\tfrac32$ 
and singles out the coefficient in the last column of Table~\ref{tab:extended}. All other terms
are polar terms of Table~\ref{tab:polar}, coefficients of $h_1$, $h_2$, and PT invariants of degree $Q\le 21$, which are all known by
Section~\ref{sec:polar}.
\end{proof}

The two relations obtained from $\PT(19,-83)$ and $\PT(21,-97)$ coincide with the relations
produced by Theorem~\ref{thm:genrank} with $r=4$ discussed above. Instead, the relation $\PT(18,-76)$, which violates (A), is new. 
It needs PT invariants only up to degree 18, so that Proposition~\ref{lem:refined} determines the last polar term without 
the PT invariants of degree 21, and the value coincides with \eqref{eq:t}.

Altogether, wall-crossing determines all eleven polar terms and five non-polar coefficients of $h_3$, 
some of them multiple times, and all of them agree with the mock modular form.

\section{Conclusion}
\label{sec-disc}

In this paper we have determined the generating function $h_3$ of D4-D2-D0 BPS indices 
(rank zero DT invariants, or MSW invariants) with three units of D4-brane charge
on the decantic threefold $X_{10}$. This is the first example of a compact CY threefold 
where such generating series has been determined for D4 charge greater than two.
In agreement with the predictions of S-duality, it is a depth-two mock modular form, given explicitly by
the solution \eqref{eq:h3AB} of the modular anomaly equation, together with the holomorphic modular ambiguity $\hh_3$ 
given by \eqref{eq:h0} with \eqref{eq:ABt}.
The main development that made this result possible is the extension of the wall-crossing theorem of~\cite{Alexandrov:2023zjb,Alexandrov:2023ltz}
to include wall-crossing involving rank-zero objects of arbitrary D4 charge
(Theorem~\ref{thm:genrank}), along with a refinement that weakens some of its conditions (Proposition~\ref{lem:refined}).
Combined with the GV invariants of $X_{10}$ obtained by direct integration up to genus 105, the iterative application of
the theorem determines all eleven polar terms of $h_3$. 
The resulting function passes several non-trivial tests: 
all its coefficients become integer after subtracting the multi-cover contributions;
its polar terms are reproduced by independent relations from different spectral flow orbits; 
and five non-polar coefficients, obtained independently from Theorem~\ref{thm:genrank}
and from Proposition~\ref{lem:refined}, some of them several times, agree with its expansion. 
These consistency checks leave no doubt that our function represents the correct result.

To go to higher D4 charges, we again need two ingredients at every step: i) a solution of the modular anomaly $\han_r$, and 
ii) polar terms which fix the holomorphic modular ambiguity $\hh_r$.
Fortunately, the first ingredient is already available in the one-parameter case for arbitrary D4 charge \cite{Alexandrov:2024wla}.
However, it is worth stressing that the  construction of the solution of the modular anomaly equation 
used in the body of this paper does not generalize to $r\geq 4$
(essentially because the required anomalous coefficients such as $\gi{2,1,1}$ 
can no longer be captured by the generating functions of higher rank Vafa--Witten invariants), 
and the more general construction in \cite{Alexandrov:2024wla} valid for any $r\geq 2$ will be required. 
For completeness, in Appendix \ref{app:second} we express the same $h_3$ in terms of this different solution.

As for the polar terms, they require the knowledge of GV invariants of very high genus.
While the generating function $h_3$ does provide new boundary conditions 
for direct integration of the topological string, the current Theorem~\ref{thm:genrank} 
and Proposition~\ref{lem:refined} can only reach up to genus 120. 
This is not enough to find the next generating function $h_4$, 
which (using the same strategy as in this paper) requires GV invariants up to genus $206$. 
In upcoming work~\cite{CYCLOPS:inprogress}, we shall devise a different strategy which turns out to 
be rather more powerful.\footnote{While this paper was readied for submission,  two related papers appeared on arXiv \cite{Wang:2026ezh,Wang:2026jam}.
While the first  rederives already known MSW invariants, the second computes
polar terms on the decantic and a few other one-parameter models for higher D4 charges (up to $r=50$ for $X_{10}$).
Unfortunately, \cite{Wang:2026jam} computes only a part of polar terms so that finding the generating functions still remains an open problem.}

\section*{Acknowledgements}
We thank all members of the CYCLOPS collaboration,
in particular Soheyla Feyzbakhsh, for discussions.
We acknowledge support from Anthropic under their AI for Science programme. Claude Code and OpenAI Codex were used for
generalizing the wall-crossing theorem from \cite{Alexandrov:2023zjb,Alexandrov:2023ltz}, computing $q$-expansions 
and analytic expressions for the generating functions,
and for preparing the preliminary draft~\cite{CYCLOPS:h3} released with the announcement~\cite{Alexandrov:2026ubk}. 
The authors assume responsibility for the results presented here. 
A.K.'s research is supported by the Leverhulme Grant LIP-2023-007 “Quantum Geometry and Arithmetic”.

\appendix

\section{Proof of the wall-crossing formula at general rank}\label{app:proof}

In this appendix, we prove Theorem~\ref{thm:genrank}, Propositions~\ref{prop:rec}, \ref{prop:range}, \ref{lem:refined} 
and Corollary~\ref{cor:iso}. 
The proof follows the structure of the proof of Theorem~1 in Appendix~A of~\cite{Alexandrov:2023ltz}, which is an analogue of 
Theorem~\ref{thm:genrank} for $r=2$.

\subsection{Setting and inputs}
\label{ap-inputs}

In our proofs, we will extensively use various ingredients introduced in Section \ref{sec:thm}.
For convenience, we collect here their brief summary.
\begin{itemize} 
\item 
The tilt stability conditions are labeled by points $(b,w)$ of the domain $U=\{(b,w):w>b^2/2\}$ 
and give rise to the invariants $\Om_{b,w}(\gamma)$ and $\bOm_{b,w}(\gamma)$. 
For a class $\gamma$ with $\ch_0\ne0$, the tilt slope $\nu_{b,w}(\gamma)$ \eqref{nu-slop}
is the slope of the line passing through $(b,w)$ and the point $\Pi(\gamma)$ \eqref{eq:Pi},
and the walls of marginal stability are also straight lines passing through $\Pi(\gamma)$.
For $\ch_0=0$, the slope is constant on $U$ and the walls lie on lines of this slope.
More precisely, as in~\cite[\S2.3]{Alexandrov:2023zjb}, 
a wall for $\gamma$ is a segment $\ell\cap U$ of a line through $\Pi(\gamma)$
(or, for $\ch_0=0$, of a line of slope $\nu_{b,w}(\gamma)$) 
such that some object of class $\gamma$ is strictly $\nu_{b,w}$-semi-stable for all $(b,w)\in\ell\cap U$. 
Note that according to this definition $\bOm_{b,w}(\gamma)$ need not jump across a wall.
It is obvious that the semi-stability of an object does not change within the chambers bounded by its walls.

\item
PT-type classes are objects with Chern vector $\bfv=(-1,0,\beta,-m)$.
At large volume and $b>0$, their BPS index is $\PT(Q,m)$ where $Q=\beta\cdot H$. 
D4-D2-D0 bound states are represented by rank-zero classes $\bfu_i=(0,r_iH,\beta_i,d_i)$ with $r_i\ge1$.
The Euler pairing of the rank $-1$ and rank 0 classes is
\begin{equation}
\chi(\bfv,\bfu_i)=r_iQ-d_i-\frac{r_ic_2}{12}\, .
\end{equation}

\item 
For walls $\ell$ of $\bfv$ that are on or above its BMT line $\ell_f$ \eqref{eq:lf}, 
we write $b^\ell_\pm$ for the end points of the chord $\ell\cap\overline U$.
For walls $\ell_{c,x'}$ where $\bfv$ decays into $\bfv'(c)$ \eqref{def-v1c} and rank 0 classes, 
this condition is equivalent to the bound \eqref{def-Xc}, i.e. $s_{c,x'}\ge\alpha\iff x'\le X_c$ in terms of the slope 
$s_{c,x'}$ \eqref{slope-s} and the parameters $(x,\alpha)$ introduced in \eqref{defxQ}.

\item 
For an integer $c$, twisting by $\cO(-cH)$ (spectral flow) acts on the $(b,w)$-plane by 
\be 
T_c(b,w)=\(b-c,\,w-cb+\frac{c^2}2\),
\label{defTc}
\ee 
which preserves $w-b^2/2$ and hence $U$. The BPS indices satisfy the invariance property 
$\bOm_{b,w}(\gamma\otimes\cO(cH))=\bOm_{T_c(b,w)}(\gamma)$. 
\end{itemize}

The proofs rely on the following set of known results:\footnote{The bounds \ref{inp-Chern} and \ref{inp-Cast} 
	were derived assuming the BMT inequality. For them too, it is sufficient that it holds for integer $b$ 
	as explained in footnote \ref{foot-BMT}.}
\begin{itemize}
\inpitem{inp-BMT} \emph{BMT bound.} 
No semi-stable object of class $\bfv$ exists along $\ell\cap U$ for any line $\ell$ through $\Pi(\bfv)$ 
such that $\ell\cap U$ lies below $\ell_f$ and crosses at least one vertical line with integer $b$.

\inpitem{inp-pos} \emph{Positivity.} 
The central charge \eqref{eq:Zbw} of every $\nu_{b,w}$-semi-stable object satisfies 
${\rm Im}\,Z_{b,w}\ge0$~\cite[Lemma~3.2.1]{Bayer:2011xb}, i.e.
\be 
\ch_1\cdot H^2-b\,\ch_0H^3\ge0.
\label{pos-ineq}
\ee 
The factors of a destabilizing sequence (or the Jordan--H\"older factors) along a wall $\ell$ remain $\nu_{b,w}$-semi-stable 
of the same phase along the whole segment $\ell\cap U$~\cite{maciocia2014computing,MacriSchmidt}, so that this inequality holds for them 
for all $b^\ell_-<b<b^\ell_+$. Therefore, for a factor with $\ch_{\le1}=(n,cH)$, 
it gives $c\ge nb^\ell_+$ if $n>0$ and $c\ge nb^\ell_-$ if $n<0$.

\inpitem{inp-BG} \emph{Bogomolov--Gieseker bound} \cite[Cor.7.3.2]{Bayer:2011xb}. 
Semi-stable objects satisfy 
\be 
\(\ch_1^2-2\ch_0\ch_2\)\cdot H \ge0.
\label{BG-ineq}
\ee
This implies that a semi-stable object with
$\ch_{\le2}=(-1,-cH,-\tfrac{c^2}2H^2)$ is $\cO(cH)[1]$~\cite[Prop.4.20(ii)]{Bayer:2020theta}.

\inpitem{inp-Chern} \emph{Chern-number bound} \cite[Lemma~B.3]{Feyzbakhsh:2021rcv}. 
A rank-zero slope-semi-stable sheaf with $\ch_1=r_iH$, $r_i\ge1$, has 
\be
\ch_3\le\frac{(\ch_2\cdot H)^2}{2\kappa r_i}+\frac{\kappa r_i^3}{24}.
\label{Chern-ineq}
\ee

\inpitem{inp-Cast} \emph{Castelnuovo bound} \cite[Th.2]{Alexandrov:2023zjb}. 
$\PT(Q,m)=0$ unless 
\be 
m\ge-\(\frac{Q^2}{2\kappa}+\frac{Q}2\).
\label{Cast-ineq}
\ee 

\inpitem{inp-WCF} \emph{Wall-crossing formula} 
of Joyce--Song and Kontsevich--Soibelman~\cite{Joyce:2008pc,Kontsevich:2008fj}, in which only
classes of Jordan--H\"older factors of semi-stable objects of class $\bfv$ occur.

\end{itemize}

\subsection{Walls and wall-crossing}

In this subsection we collect the results on which the proofs below are based: the geometry of the lines on which walls can lie, 
the Jordan--H\"older factors along them, and the resulting jump of the rank $-1$ invariants.

\subsubsection{Geometry of walls}

We start with the geometry of lines through the point $\Pi(\bfv)$ in the tilt stability plane.

\begin{lemma}\label{lem:geom}
(i) Let $y\ge0$ and $\sigma\ge\sqrt{2y}$. The line through $(0,-y)$ of slope $\sigma$ meets $\partial U$ at the points
$b_\pm(\sigma)=\sigma\pm\sqrt{\sigma^2-2y}$, with $b_-$ decreasing and $b_+$ increasing in $\sigma$, and its chord satisfies
$b_+(\sigma)-b_-(\sigma)>b_-(\sigma)$ if and only if $\sigma>\tfrac32\sqrt y$.

(ii) The walls for $\bfv$ crossing a line $b=B$ with $B\in\IZ_{\ge1}$ inside $U$ lie on lines through
$\Pi(\bfv)=(0,-x)$ of slope $s\ge\alpha$, i.e.\ they lie on or above $\ell_f$.
Different walls do not meet inside $U$.

(iii) Condition (B) is equivalent to $b_-<R+1<b_+$. If $\alpha>\sqrt{2x}$, which holds under (A) as well as under (B), 
then $b_\pm\equiv b_\pm(\alpha)$ are real and every wall for $\bfv$ as in (ii) satisfies $b^\ell_-\le b_-$ and $b^\ell_+\ge b_+$. 
If moreover (A) holds, then every such wall satisfies $b^\ell_+-b^\ell_-\ge b_+-b_->b_-\ge b^\ell_-$.
\end{lemma}
\begin{proof}
(i) The line $w=\sigma b-y$ intersects $\partial U$, $w=\tfrac{b^2}2$, at the roots of $b^2-2\sigma b+2y=0$, which are real for 
$\sigma\ge\sqrt{2y}$. Their monotonicity in $\sigma$ follows by differentiating. The condition on the chord reads 
$3\sqrt{\sigma^2-2y}>\sigma$, which for $\sigma>0$ is equivalent to $9(\sigma^2-2y)>\sigma^2$, i.e.\ to $\sigma^2>\tfrac94\,y$.

(ii) For $b>0$, a line through $\Pi(\bfv)$ of slope $s<\alpha$ lies strictly below $\ell_f$. If it crosses $b=B$
inside $U$, then by \ref{inp-BMT} it is not a wall. 
Two lines through $\Pi(\bfv)\notin  U$ meet only at this point and hence do not intersect inside $U$.

(iii) $b_-<R+1<b_+$ holds iff $(R+1)^2-2\alpha(R+1)+2x<0$, i.e.\ iff $\alpha>\tfrac x{R+1}+\tfrac{R+1}2$, which is (B).
The r.h.s.\ is at least $\sqrt{2x}$, while under (A) $\alpha>\tfrac32\sqrt x\ge\sqrt{2x}$. For $\alpha>\sqrt{2x}$, 
$b_\pm$ are real, and by (i) and (ii) every wall, of slope $s\ge\alpha$, has $b^\ell_-=b_-(s)\le b_-$ and $b^\ell_+=b_+(s)\ge b_+$.
Finally, under (A), (i) with $(y,\sigma)=(x,\alpha)$ gives $b_+-b_->b_-$, so that $b^\ell_+-b^\ell_-\ge b_+-b_->b_-\ge b^\ell_-$.
\end{proof}

Thus, condition (A) of Theorem~\ref{thm:genrank} means that the chord of $\ell_f$, and hence of every wall on or above it, 
satisfies $b_+-b_->b_-$, while condition (B) means that the vertical line $b=R+1$ crosses $\ell_f$, and hence every wall, inside $U$.

\subsubsection{Jordan--H\"older factors}

The next lemma shows that the relevant rank zero classes have no walls on or above a line through $\Pi(\bfv)$ with a long enough chord, 
describes the Jordan--H\"older factors along a wall and shows that every wall is one of the lines $\ell_{c,x'}$, 
labeled by the D4 charge $c$ carried away by the rank zero factors and the D2 charge $Q'=\kappa x'$ of the remaining rank $-1$ factor.

\begin{lemma}\label{lem:factors}
Let $\ell$ be a line through $\Pi(\bfv)$ in the region $b>0$ whose chord satisfies $b^\ell_+-b^\ell_->b^\ell_-$. Then:

(o) a rank zero class $\bfu$ with $\ch_1=rH$, $1\le r\le b^\ell_-$, whose tilt slope equals the slope of $\ell$, has no wall on or above $\ell$:
its $\nu_{b,w}$-semi-stable objects along $\ell$ remain semi-stable up to large volume and are slope-semi-stable sheaves, and its invariant along $\ell$
and above it is $\bOm_\infty(\bfu)$.

If moreover $\ell$ is a wall for $\bfv$, let $E_j$ be the 
Jordan--H\"older factors along $\ell$ of an object $E$ of class $\bfv$ which is strictly $\nu_{b,w}$-semi-stable along $\ell$. Then: 

(i) exactly one factor, $E_1$, has rank $-1$; it has class $\bfv'(c)$~\eqref{def-v1c} with $\bfv'=(-1,0,\beta',-m')$, 
$Q'=\beta'\cdot H\ge0$, where $c$ is the total D4 charge of the other factors and satisfies $1\le c\le b^\ell_-$; moreover, 
$\ell=\ell_{c,x'}$ with $x'=Q'/\kappa$;

(ii) all other factors have rank zero, with classes $\bfu_i$ such that $\ch_1=r_iH$, $1\le r_i\le c$, and 
$\beta_i\cdot H=\kappa r_i s_{c,x'}$, so that (o) applies to them;

(iii) if $\ell$ crosses the line $b=B$ with $B\in\IZ_{\ge1}$ inside $U$, then $c\le B-1$.
\end{lemma}
\begin{proof}
\emph{(o)} 
Let $E_0$ be a $\nu_{b,w}$-semi-stable object of class $\bfu$ along $\ell$. 
We show that there is no wall for $\bfu$ on or above $\ell$. The following argument is a variant of the proof of
Lemma~1 of~\cite{Alexandrov:2023zjb}. Since $\ch_0(E_0)=0$, its tilt slope
$\nu_{b,w}(E_0)=s_0$ is constant on $U$, so that its walls lie on lines of slope $s_0$, as does $\ell$.
Lines of slope $s_0$ on or above $\ell$ meet $\partial U$ along chords at least as long as that of $\ell$. Let $F\to E_0\to G$ destabilize $E_0$ along
such a wall $\ell'$, with chord $[b'_-,b'_+]$, and $\ch_{\le1}(F)=(n',r'H)$, so that $\ch_{\le1}(G)=(-n',(r-r')H)$. Then $n'\ne0$, since rank
zero objects have constant tilt slope. By \ref{inp-pos} applied to $F$ and $G$ along $\ell'$, for $n'>0$
we have $r'\ge n'b'_+$ and $r-r'\ge-n'b'_-$, hence $r\ge n'(b'_+-b'_-)\ge b'_+-b'_-$, and the same follows
for $n'<0$ with $F$ and $G$ exchanged. This contradicts $r\le b^\ell_-<b^\ell_+-b^\ell_-\le b'_+-b'_-$. 
Hence $E_0$ remains $\nu_{b,w}$-semi-stable up to
large volume, where it is a slope-semi-stable sheaf by~\cite[Lemma~2.7(c)]{Bayer:2016bms}. Conversely, by the same lemma, a slope-semi-stable sheaf of class $\bfu$
is $\nu_{b,w}$-semi-stable for $w\gg1$, and hence along $\ell$. Thus the invariant of $\bfu$ is constant from $\ell$ up to large volume.

\emph{Ranks.} Let $\ch_{\le1}(E_j)=(n_j,c_jH)$, so that $\sum_jn_j=-1$ and $\sum_jc_j=0$. By \ref{inp-pos}, $c_j\ge n_jb^\ell_+$ if $n_j>0$ and 
$c_j\ge n_jb^\ell_-$ if $n_j<0$, while $c_j\ge1$ if $n_j=0$, since a class with $\ch_{\le1}=0$ has $\nu_{b,w}=+\infty$ and cannot have 
the same tilt slope as $E$ along $\ell$. Let $n_+=\sum_{n_j>0}n_j$ and $c_+=\sum_{n_j>0}c_j$ be the total rank and D4 charge of the 
factors of positive rank. The factors of negative rank then have total rank $-1-n_+$. Since $\sum_jc_j=0$, these inequalities give
\begin{equation}\label{eq:nplus}
n_+b^\ell_+\le c_+\le(1+n_+)\,b^\ell_- ,
\end{equation}
i.e.\ $n_+(b^\ell_+-b^\ell_-)\le b^\ell_-$, so that $n_+=0$ due to the assumption on $b^\ell_\pm$. 
Hence the factors of negative rank have total rank $-1$, so that there is exactly one of them, $E_1$, with $c_1\ge-b^\ell_-$. 
All other factors, of which there is at least one since $E$ is strictly semi-stable, then have rank zero and $c_j\ge1$,
so that $c=-c_1$ satisfies $1\le c\le b^\ell_-$. 

\emph{The rank $-1$ factor.} Since $\ch_{\le1}(E_1)=(-1,-cH)$, the class of $E_1\otimes\cO(-cH)$ has $\ch_1=0$ and is of the form
$\bfv'=(-1,0,\beta',-m')$, i.e.\ $E_1$ has class $\bfv'(c)$. Since $\ch_1(\bfv')=0$, $\ch_2\cdot H\in\Z$, and $Q'\ge0$ by \ref{inp-BG}.
Next, we note that along $\ell$, every factor has the same tilt slope as $E$, 
which is the slope of the line through $(b,w)$ and $\Pi(\bfv)$. 
Hence $\Pi(E_1)=(c,\tfrac{c^2}2-x')\in\ell$, so that $\ell$ passes through $(0,-x)$ and $(c,\tfrac{c^2}2-x')$, i.e.\ $\ell=\ell_{c,x'}$ 
with slope given by $s_{c,x'}$ \eqref{slope-s}.

\emph{The rank zero factors.} 
A rank zero factor $\bfu_i$ has $\ch_1=r_iH$ with $r_i=c_j$, so that $1\le r_i\le c$, and constant tilt slope $\tfrac{\beta_i\cdot H}{\kappa r_i}$. 
Equating it to $s_{c,x'}$ gives the expression for $\beta_i\cdot H$, and (o) applies since $r_i\le c\le b^\ell_-$.

\emph{The bound on $c$.} If $\ell$ crosses the line $b=B$ inside $U$, then $c\le b^\ell_-<B$, and hence $c\le B-1$ since $c$ and $B$ are integers.
\end{proof}

\begin{remark}
Lemma~\ref{lem:factors} is a generalization of Lemma~1 of~\cite{Alexandrov:2023ltz}. They differ in several aspects. 
First, it is stated for all Jordan--H\"older factors of $E$ along $\ell$, as required by the wall-crossing formula \ref{inp-WCF},
and not only for a two-term destabilizing sequence.
Second, the assumption $0<b_-<r+1$ is dropped, so that one obtains $c\le b^\ell_-$ instead of $c\le r$. 
For walls crossing the line $b=R+1$ inside $U$, which under (B) include all walls on or above $\ell_f$, 
(iii) gives $c\le R=r+1$, i.e.\ one more value of $c$ is allowed than in~\cite{Alexandrov:2023ltz}.
Third, the assumption $b_+-b_->b_-$ on the chord of $\ell_f$, i.e.\ condition (A), is replaced by the same assumption on the chord of $\ell$. 
For walls on or above $\ell_f$, the latter is weaker, since it follows from (A) by Lemma~\ref{lem:geom}(iii). 
This is what allows us to apply the lemma at the lower levels of the recursion in Proposition~\ref{prop:rec}, 
where only~\eqref{eq:reccond} is available, and, with a modified argument, under the hypotheses of Proposition~\ref{lem:refined}.
Finally, in the setting of Theorem~\ref{thm:genrank}, the terms with $c=R$ are removed by (C) (Lemma~\ref{lem:noR}).
\end{remark}

The next lemma shows how the contribution of a wall is related by spectral flow to an invariant of the rank $-1$ class $\bfv'$. 
It ensures that the lower-level invariants produced by a wall again satisfy the condition~\eqref{eq:reccond} of 
Proposition~\ref{prop:rec}, so that the recursion can be iterated, and that, under (B), every wall can be crossed along 
the vertical line $b=R+1$.

\begin{lemma}\label{lem:flow}
Let $c\ge1$, $x'\ge0$, $\ell=\ell_{c,x'}$, and, for $B\in\IR$, let $p_B=(B,s_{c,x'}B-x)$ be the point of $\ell$ with $b=B$. 
Then: 

(i) $T_c(p_B)=(B-c,w^B_{c,x'})$, with $w^B_{c,x'}$ as in~\eqref{eq:Ypwpp}.

(ii) If $p_B\in\overline U$ and $B>c$, then $c\le b^\ell_-$, $T_c(p_B)\in\overline U$, and $T_c(\ell)$ is the line through 
$\Pi(\bfv')=(0,-x')$ and $T_c(p_B)$, with chord $[b^\ell_--c,b^\ell_+-c]$. The class $\bfv'$ satisfies~\eqref{eq:reccond} at 
$T_c(p_B)$, i.e.\ $\tilde\sigma=\tfrac{w^B_{c,x'}+x'}{B-c}>\tfrac32\sqrt{x'}$, if and only if $b^\ell_+-b^\ell_->b^\ell_--c$, 
which holds in particular if $b^\ell_+-b^\ell_->b^\ell_-$.

(iii) If (B) holds and $x'\le X_c$, i.e.\ $\ell$ lies on or above $\ell_f$, then $p_{R+1}\in U$ and
$T_c(p_{R+1})=(R+1-c,w_{c,x'})\in U$.
\end{lemma}
\begin{proof}
(i) Using \eqref{defTc} and $c\,s_{c,x'}=\tfrac{c^2}2+x-x'$, 
it is straightforward to check that
\be 
T_c(p_B)=\(B-c,\,s_{c,x'}B-x-cB+\frac{c^2}2\)=\(B-c,w^B_{c,x'}\).
\ee

(ii) The point $(c,\tfrac{c^2}2-x')$ of $\ell$ lies on or below $\partial U$, so that $c\notin(b^\ell_-,b^\ell_+)$.
Since $c<B\le b^\ell_+$, it follows that $c\le b^\ell_-$. 
Furthermore, $T_c$ is an affine map preserving $\overline U$ and $\partial U$, acting on $b$ by $b\mapsto b-c$ and 
sending $(c,\tfrac{c^2}2-x')$ to $(0,-x')$. Hence $T_c(\ell)$ passes through $(0,-x')$ and $T_c(p_B)$, and its chord is 
$[b^\ell_--c,b^\ell_+-c]\subset[0,\infty)$, whose midpoint $\tilde\sigma$ is positive. 
Lemma~\ref{lem:geom}(i) with $(y,\sigma)=(x',\tilde\sigma)$ then gives the stated equivalence.

(iii) The condition $x'\le X_c$ is equivalent to $s_{c,x'}\ge\alpha$, so by (B) and Lemma~\ref{lem:geom}(iii),
$b^\ell_-\le b_-<R+1<b_+\le b^\ell_+$. Thus, $p_{R+1}$ lies strictly inside the chord, i.e.\ in $U$, 
and so does its image under $T_c$, which preserves $U$.
\end{proof}

\subsubsection{Jump across a wall}
\begin{lemma}\label{lem:wcf}
Let $\ell$ be a line through $\Pi(\bfv)$ in the region $b>0$ for which the conclusion (o) and, if $\ell$ is a wall, 
the conclusions (i) and (ii) of Lemma~\ref{lem:factors} hold. 
(This is the case if $b^\ell_+-b^\ell_->b^\ell_-$, and hence, 
by Lemma~\ref{lem:geom}(iii), follows from (A) for every line on or above $\ell_f$.) 
Then for any point $p\in\ell\cap U$,
\be
\bOm_+(\bfv)-\bOm_-(\bfv)=\sum_{(c,Q',m'):\ \ell_{c,x'}=\ell}\cW_{c,x'}(m')\,\bOm_{p^+}\big(\bfv'(c)\big),
\label{eq-lem5}
\ee
where $\bOm_\pm(\bfv)$ are the invariants just above and below $\ell$,
$x'=Q'/\kappa$, $\bfv'(c)$ is the class~\eqref{def-v1c}, and the weight $\cW_{c,x'}(m')$ is defined in \eqref{eq:W}.
If $\ell$ is not a wall, both sides vanish.
\end{lemma}
\begin{proof}
We first show that the r.h.s. vanishes unless $\ell$ is a wall. A term is non-zero only if $\bOm_{p^+}(\bfv'(c))\ne0$ and
the invariants $\bOm_\infty(\bfu)$ of its rank zero factors are also non-vanishing. 
Then, by closedness of semi-stability, there is an object of class $\bfv'(c)$ which is semi-stable at $p$. 
It is semi-stable along the whole $\ell$, because the walls of $\bfv'(c)$ different from $\ell$ meet $\ell$ only at $\Pi(\bfv'(c))\notin U$
(for the same reason, $\bOm_{p^+}(\bfv'(c))$ does not depend on the choice of $p\in\ell\cap U$). 
Hence, the positivity \ref{inp-pos} holds for it for all $b^\ell_-<b<b^\ell_+$, which gives $c\le b^\ell_-$. 
Since the rank zero factors have $r\le c$, by (o) of Lemma~\ref{lem:factors} there are also
slope-semi-stable sheaves of the classes of the rank zero factors which are semi-stable along $\ell$. 
The total direct sum of all these objects is strictly semi-stable of class $\bfv$
along $\ell$, so that $\ell$ is a wall. Thus, if $\ell$ is not a wall, the r.h.s. must vanish.
In this case, the l.h.s. vanishes as well, 
since the semi-stable objects of class
$\bfv$ are the same on both sides of $\ell$. 

Let now $\ell$ be a wall. 
Denote by $\mathfrak g$ the Lie algebra with basis $e_\gamma$ satisfying the commutation relations 
\be 
[e_\gamma,e_{\gamma'}]=(-1)^{\chi(\gamma,\gamma')}\chi(\gamma,\gamma')e_{\gamma+\gamma'}.
\ee 
By \ref{inp-WCF}, at $p\in\ell$ the products $\prod\exp(\bOm_{p^\pm}(\gamma)e_\gamma)$ 
over the classes having the same phase as $\bfv$ at $p$, ordered by their phases at $p^\pm$, coincide. 
We are interested in the terms proportional to $e_{\bfv}$ in the expansion of these products. 
Besides $\bOm_{p^\pm}(\bfv)e_{\bfv}$, they come from sets of several classes $\gamma_j$ with $\sum_j\gamma_j=\bfv$. 
Such a term is non-zero only if all $\gamma_j$ carry semi-stable
objects, whose direct sum is then strictly semi-stable of class $\bfv$ along $\ell$.
Then, by Lemma~\ref{lem:factors}, one of $\gamma_j$ has rank $-1$ and all others are 
rank zero classes to which (o) applies. 
Thus, we can restrict the products to classes of these two types, which we denote by $\bfv-\bfu$ and $\bfw$, respectively,
so that $\bfu$ is also of rank zero.
All rank zero classes $\bfw$ have the same constant slope $s_{c,x'}$, 
whereas the slope of every rank $-1$ class $\bfv-\bfu$ is larger than $s_{c,x'}$ just above $\ell$ 
and smaller just below it, since $\Pi(\bfv-\bfu)$ lies on $\ell$ to the left of its chord. 
Thus, the order of the rank zero and rank $-1$ classes is reversed across $\ell$. 
Besides, by (o) the invariants of the rank zero classes equal $\bOm_\infty(\bfw)$ on both sides of $\ell$. 
Their Lie algebra elements commute since for two such classes $\chi(\bfw_i,\bfw_j)\propto r_i\,\beta_j\cdot H-r_j\,\beta_i\cdot H=0$, 
and for the same reason $\chi(\bfv-\bfu,\bfw)=\chi(\bfv,\bfw)\equiv\chi_{\bfw}$. 

Discarding brackets of two rank $-1$ classes (contributing only to rank $-2$), 
the identity between the ordered products implies 
\be 
Y^-=e^{\mathrm{ad}X}Y^+,
\qquad 
X=\sum_{\bfw}\bOm_\infty(\bfw)e_{\bfw},
\quad 
Y^\pm=\sum_{\bfu}\bOm_{p^\pm}(\bfv-\bfu)e_{\bfv-\bfu},
\ee 
where $\bfw$ and $\bfu$ run independently over all rank zero classes of slope $s_{c,x'}$, 
and $\bfu$ can also vanish.\footnote{Whether the identity reads 
	$Y^-=e^{\mathrm{ad}X}Y^+$ or $Y^-=e^{-\mathrm{ad}X}Y^+$ depends on the ordering 
	of the product (by increasing or decreasing phase) and on the sign convention for the bracket. 
	We fix it by the primitive case: for a single rank zero factor
	$\bfu$, the first form gives 
	$\bOm_+(\bfv)-\bOm_-(\bfv)=(-1)^{\chi_{\bfu}}\chi_{\bfu}\bOm_\infty(\bfu)\bOm_+(\bfv-\bfu)$, 
	which is the primitive 
	wall-crossing formula for a bound state of $\bfv-\bfu$ and $\bfu$ that exists above the wall, 
	as it does when $\chi_{\bfu}<0$.} 
Let us identify the rank $-1$ generators with formal monomials, $e_{\bfv-\bfu}\leftrightarrow t^{\bfv-\bfu}$, 
where $t^{\gamma}t^{\gamma'}=t^{\gamma+\gamma'}$. 
Since $\chi(\bfw,\bfv-\bfu)=-\chi_{\bfw}$, the operator $e^{\mathrm{ad}X}$ then
acts as multiplication by $e^{-A}$, where $A=\sum_{\bfw} (-1)^{\chi_{\bfw}}\chi_{\bfw}\bOm_\infty(\bfw)t^{\bfw}$.
Comparing the coefficients of $t^{\bfv}$, one obtains
\be 
\bOm_-(\bfv)-\bOm_+(\bfv)=\sum_{\bfu\neq0}\bOm_+(\bfv-\bfu)[e^{-A}]_{\bfu},
\ee
where $[\;\cdot\; ]_{\bfu}$ denotes the coefficient of $t^{\bfu}$. 
Since $\Pi(\bfv-\bfu)\in\ell$, one has $\bfv-\bfu=\bfv'(c)$ with $c$ the D4 charge of $\bfu$ and $\ell_{c,x'}=\ell$. 
Expanding the exponential and collecting the terms with the same $(c,Q',m')$ gives the weights \eqref{eq:W}, which proves \eqref{eq-lem5}.
\end{proof}

\begin{remark}
The r.h.s. of \eqref{eq-lem5} involves the invariant of $\bfv'(c)$ just above $\ell$.
This specification cannot be dropped because the line $\ell$ is
in general also a wall for $\bfv'(c)$ since $\Pi(\bfv'(c))\in\ell$. 
In fact, the jumps of all rank $-1$ classes $\bfv-\bfu$ across $\ell$ are governed by the same rank zero factors, 
and expressing them through the invariants above $\ell$ gives the
weights~\eqref{eq:W}.
\end{remark}

The next lemma will be used in the proof of Theorem~\ref{thm:genrank} and relies on Proposition~\ref{prop:rec},
which will be proven in the next subsection. 

\begin{lemma}\label{lem:noR}
Assume (A), (B) and (C). Then on every wall for $\bfv$ on or above $\ell_f$, the terms with $c=R$ in the wall-crossing formula of
Lemma~\ref{lem:wcf} vanish.
\end{lemma}
\begin{proof}
Let $\ell=\ell_{R,x'}$, so $0\le x'\le X_R$, and $Q'=\kappa x'$. Since Lemma~\ref{lem:wcf} holds at any point of $\ell\cap U$, we may take
$p=p_{R+1}\in\ell$, which lies in $U$ by Lemma~\ref{lem:flow}(iii). 
Twisting with parameter $R$, we obtain $\bOm_{p^+}(\bfv'(R))=\bOm_{T_R(p)^+}(\bfv')$ with $T_R(p)=(1,w_{R,x'})$. 
By Lemma~\ref{lem:flow}(ii) with $c=R$ and $B=R+1$, $\bfv'$ satisfies~\eqref{eq:reccond} at this point. 
Hence, by Proposition~\ref{prop:rec} with $B=1$,
this invariant equals $\PT(Q',m')$, which vanishes for $m'<-\tfrac\kappa2x'(x'+1)$ by \ref{inp-Cast}. On the other hand, the weight
$\cW_{R,x'}(m')$ vanishes for $m'>M_{R,x'}$ by~\eqref{eq:m1max}. A non-vanishing term therefore needs
$-\tfrac\kappa2x'(x'+1)\le M_{R,x'}$. Since $s_{R,x'}=\tfrac R2+\tfrac{x-x'}R$ and $\frac{m}{\kappa}=-\tfrac23\alpha x$,
one finds
\be
\frac{M_{R,x'}}\kappa=-\frac23\,\alpha x+\frac{(x-x')^2}{2R}+\frac{R(x+x')}2\, .
\ee
Therefore, this condition is equivalent to $\alpha\le A_{x'}$ with $A_{x'}$ as in~\eqref{eq:Ax}, but this contradicts (C).
Thus, the contributions with $c=R$ are not allowed.
\end{proof}

\begin{remark}
The threshold $A_{x'}$ in (C) has a simple meaning. 
Since $\alpha=-\tfrac{3m}{2\kappa x}$, the condition $\alpha>A_{x'}$ \eqref{eq:Ax} is equivalent to
the following inequality
\begin{equation}
-\frac m\kappa>\frac{(x-x')^2}{2R}+\frac{R\,(x+x')}{2}+\frac{x'(x'+1)}{2}.
\end{equation}
As the proof shows, the r.h.s. is an upper bound on the values of $-m/\kappa$ for which a term with $c=R$ on the wall $\ell_{R,x'}$ can be non-zero. 
The first two terms come from the bound $m'\le M_{R,x'}$~\eqref{eq:m1max}, i.e.\ from the Chern-number bound for
the rank zero factors, of total D2 charge $\kappa\big(x-x'+\tfrac{R^2}2\big)$, 
and from the twist by $\cO(RH)$.
The third is the Castelnuovo bound $-m'\le\tfrac\kappa2\,x'(x'+1)$ for $\PT(Q',m')$.
Consider, e.g., the case $x'=0$ which means that $E_1=\cO(RH)[1]$
and the rank zero factors have total class $\bfv-[\cO(RH)[1]]$ of D4 charge $R$. 
This class can split into $k\ge2$ rank zero factors, as acknowledged in (C$'$), 
but the bound $M_{R,0}$ of the trivial partition is the weakest one, cf.~\eqref{eq:m1maxp}, so that
$A_0$ is the relevant threshold for all partitions. For a single rank zero factor,
$A_0=\tfrac{3x}{4R}+\tfrac{3R}4$ is the value of $\alpha$ in~\eqref{eq:alphaflow} for $r\to R$ and $\Delta=0$, and $\alpha>A_0$
means that such a factor, if it existed, would have $\Delta<0$, 
i.e.\ $\hq_0>\hq_0^{\max}$, which the Chern-number bound forbids.
\end{remark}

\subsection{Proof of the recursion}

Proposition~\ref{prop:rec} and Lemma~\ref{lem:cast} below are proven jointly by induction.
First, we assume both of them for smaller values of $B$ and establish~\eqref{eq:rec} at level $B$, 
using Lemma~\ref{lem:cast} only at the lower levels $B-c$ to restrict the range of $m'$. 
At the second step, we prove Lemma~\ref{lem:cast} at level $B$ using~\eqref{eq:rec} at the same level. 

\begin{proof}[Proof of Proposition~\ref{prop:rec}]
Let $\ell_\sigma$ be the line through $\Pi(\bfv)=(0,-x)$ and $(B,w)$, of slope $\sigma$, with chord $[b^\sigma_-,b^\sigma_+]$.
By the assumption~\eqref{eq:reccond} and Lemma~\ref{lem:geom}(i), 
the end points of the chord satisfy $b^\sigma_+-b^\sigma_->b^\sigma_-$.

\emph{Walls crossed.} Moving up along $b=B$ from $(B,w)$ to large volume where $\bOm(\bfv)=\PT(Q,m)$, one crosses the walls of $\bfv$.
They are lines $\ell$ through $(0,-x)$ of slope $s>\sigma$. They cross $b=B$ at $p_\ell=(B,sB-x)$ with $sB-x>w\ge\tfrac{B^2}2$, i.e.\ strictly
inside $U$, which implies $b^\ell_-<B<b^\ell_+$. By the parametrization below, there are finitely many such walls. 
Since $b_-(s)$ decreases and $b_+(s)$
increases with $s$ (Lemma~\ref{lem:geom}(i)), the chord of $\ell$ contains that of $\ell_\sigma$, and
\be
b^\ell_+-b^\ell_-\ \ge\ b^\sigma_+-b^\sigma_-\ >\ b^\sigma_-\ \ge\ b^\ell_- .
\ee

\emph{Factors.} By Lemma~\ref{lem:factors}, the Jordan--H\"older factors along $\ell$ are a rank $-1$ factor $E_1$
and rank zero factors of total D4 charge $c$ satisfying $1\le c\le b^\ell_-$ and, since $\ell$ crosses $b=B$ inside $U$, also $c\le B-1$.
Besides, $E_1$ has class $\bfv'(c)$ with $\bfv'=(-1,0,\beta',-m')$
and $Q'=\beta'\cdot H\ge0$, and $\ell=\ell_{c,x'}$ passes through $(c,\tfrac{c^2}2-x')$. Its slope
$s=s_{c,x'}$ \eqref{slope-s} exceeds $\sigma$ iff $x'<X^\sigma_c$. All rank zero factors $\bfu_i$ have $\beta_i\cdot H=\kappa r_i s_{c,x'}$.
Note that for $Q=0$ one has $\Pi(\bfv)\in\partial U$ and $b^\ell_-=0$, so that the condition $1\le c\le b^\ell_-$ cannot be satisfied
and there are no walls.

\emph{Induction.} The previous two steps hold for any $B\ge1$. From now on, we argue by induction on $B$. 
First, for $B=1$, the condition $1\le c\le B-1$ cannot be satisfied. 
Hence, no walls are crossed and $\mathrm{P}^{(1,w)}_{m,\beta}=\PT(Q,m)$, consistently with \eqref{eq:rec}. 
In the following, we take $B\ge2$ and assume that the proposition and Lemma~\ref{lem:cast} hold for all smaller values of $B$.

\emph{Jumps.} Since the chord of $\ell$ satisfies $b^\ell_+-b^\ell_->b^\ell_-$, 
Lemma~\ref{lem:wcf} applies and gives the jump of $\bOm(\bfv)$
across $\ell$, at $p_\ell$, with weights $\cW_{c,x'}(m')$ and the invariant of $\bfv'(c)$ just above $p_\ell$. 
After the twist, this is the invariant of $\bfv'$ just above $T_c(p_\ell)$, 
since $T_c$ maps vertical lines to vertical lines, preserving their
orientation. By Lemma~\ref{lem:flow}(i), $T_c(p_\ell)=(B-c,w_B)$ with $w_B=w^B_{c,x'}$ as
in~\eqref{eq:Ypwpp}, so this invariant is $\mathrm{P}^{(B-c,w_B)}_{m',\beta'}$.
The same holds for every line $\ell_{c,x'}$ with $x'<X^\sigma_c$, whose chord contains that of $\ell_\sigma$.
For those lines that are not walls, 
both sides of Lemma~\ref{lem:wcf} vanish, so that the sum in~\eqref{eq:rec} may run over all of them.

\emph{Next level.} Due to Lemma~\ref{lem:flow}(ii) applied at $p_\ell=p_B$, which is applicable because  $B>c$, 
$(B-c,w_B)\in\overline U$ and at this point $\bfv'$ satisfies~\eqref{eq:reccond}. 
Since $B-c<B$, the induction hypothesis applies to $\mathrm{P}^{(B-c,w_B)}_{m',\beta'}$.

\emph{Ranges.} The rank zero factors obey the Chern-number bound \ref{inp-Chern}, which gives $m'\le M_{c,x'}$ as in~\eqref{eq:m1max}. 
Furthermore, the invariant $\mathrm{P}^{(B-c,w_B)}_{m',\beta'}$
vanishes for $m'<N_{B-c,w_B}(Q')$ by Lemma~\ref{lem:cast}, 
which holds at level $B-c$ by the induction hypothesis.

Summing the jumps over all crossed walls gives~\eqref{eq:rec}. 
\end{proof}

\begin{lemma}\label{lem:cast}
Let $B$, $w$ and $\bfv$ be as in Proposition~\ref{prop:rec}. 
Then $\mathrm{P}^{(B,w)}_{m,\beta}=0$ for $m<N_{B,w}(Q)$, with $N_{B,w}$ as in~\eqref{eq:mmin}. 
\end{lemma}
\begin{proof}
Since $N_{B,w}(Q)$ is the maximum of two quantities, we have to prove the vanishing for $m$ below each of them. 
For the second one, it follows from \ref{inp-BMT}: 
for $Q>0$ the point $(B,w)$ lies strictly below the line $\ell_f$ of $\bfv$, $w=\alpha b-x$ with
$\alpha=-\tfrac{3m}{2Q}$, iff $\alpha>\sigma$, i.e.\ iff $m<-\tfrac{2Q}3\sigma=-\tfrac{2Q}{3B}\big(w+\tfrac Q\kappa\big)$. 
Then the same holds just above $(B,w)$, where $\mathrm{P}^{(B,w)}_{m,\beta}$ is evaluated. 
For $Q=0$ both quantities vanish, so that it is enough to consider the first one.

To prove the vanishing for $m$ below the first quantity, we first show that every wall $\ell_{c,x'}$ crossed in~\eqref{eq:rec} satisfies
\be
\label{eq:castcond}
x'\le x-c .
\ee
A crossed wall $\ell_{c,x'}$ has $1\le c\le B-1$ and slope $s=s_{c,x'}>\sigma\ge\tfrac B2+\tfrac xB$, 
where the last inequality holds because $w\ge\tfrac{B^2}2$. 
Besides, since $x'\ge0$, one has $s\le\tfrac c2+\tfrac xc$. 
Since $x'=x+\tfrac{c^2}2-cs$, \eqref{eq:castcond} is equivalent to $s\ge\tfrac c2+1$. 
Suppose the opposite inequality $s<\tfrac c2+1$. Then
$\tfrac B2+\tfrac xB<\tfrac c2+1\le\tfrac{B+1}2$. This implies $c=B-1$ and $x<\tfrac B2$. 
But then $\tfrac c2+\tfrac xc\ge s>\tfrac{c+1}2+\tfrac x{c+1}$ gives
$x>\tfrac{c(c+1)}2=\tfrac{B(B-1)}2\ge\tfrac B2$, a contradiction.

Now the vanishing of $\mathrm{P}^{(B,w)}_{m,\beta}$ for $m<-\tfrac{Q^2}{2\kappa}-\tfrac{Q}2$ is proven by induction on $B$. 
First, for $B=1$ this follows from the Castelnuovo bound \ref{inp-Cast}. For $B\ge2$, the first term in \eqref{eq:rec}, $\PT(Q,m)=0$ again by \ref{inp-Cast}. 
Other terms need $m'\le M_{c,x'}$ for the weight to be non-vanishing. 
Besides, by the induction hypothesis and $\mathrm{P}^{(B-c,w_B)}_{m',0}=\delta_{m',0}$, this charge should satisfy
$m'\ge-\tfrac\kappa2\,x'(x'+1)$ for the invariant of the rank $-1$ class to be non-vanishing. 
With $d=x-x'$ and $s=\tfrac{c}2+\tfrac d{c}$,
we have $M_{c,x'}=m+\kappa\big(\tfrac{c}2(x+x')+\tfrac{d^2}{2c}\big)$. 
Therefore, assuming $m<-\tfrac\kappa2x(x+1)$, one finds that
\be
M_{c,x'}+\frac\kappa2\,x'(x'+1)<\frac{\kappa}{2c}\,(c-d)\big(c(x+x')-d\big)\le0,
\ee
since $d\ge c$ by~\eqref{eq:castcond} and $c(x+x')-d\ge 2x'\ge0$. This makes it impossible to simultaneously satisfy 
the above two bounds on $m'$ and thus no term survives in \eqref{eq:rec}, which proves the statement.
\end{proof}

Lemma~\ref{lem:cast} means that the Castelnuovo bound \ref{inp-Cast} continues to hold at all levels of the recursion, 
and that in addition $\mathrm{P}^{(B,w)}_{m,\beta}=0$ if $m<-\tfrac{2Q}{3B}\big(w+\tfrac Q\kappa\big)$, 
which is the BMT bound \ref{inp-BMT} at the point $(B,w)$. 
Applied to the class $\bfv'$ at the point $(B-c,w_B)$, it gives the lower bound on $m'$ in~\eqref{eq:rec}, 
which is used in the proof of Proposition~\ref{prop:rec} above.
Besides, the proof of the lemma shows that the D2 charge of the rank $-1$ class decreases along the recursion: 
by~\eqref{eq:castcond}, $Q'\le Q-\kappa c$, so that it drops by at least $\kappa c$ at each step.

\subsection{Proof of the main theorem}
\begin{proof}[Proof of Theorem~\ref{thm:genrank}]
The theorem follows from Proposition~\ref{prop:rec} applied to $\bfv$ at the point $(R+1,w)$ with $w=\sigma(R+1)-x$, 
where $\sigma$ is slightly smaller than $\alpha$. This point lies on the line $b=R+1$ just below $\ell_f$. 
The conditions (A) and (B) ensure that the proposition is applicable:
\begin{itemize}
\item 
By Lemma~\ref{lem:geom}(iii), (B) is equivalent to $b_-<R+1<b_+$, so that $\ell_f$ crosses the line $b=R+1$ strictly inside $U$. 
Hence, for $\sigma$ close enough to $\alpha$, one has $w\ge\tfrac{(R+1)^2}2$.
\item 
By (A), for $\sigma$ close enough to $\alpha$, one has $\sigma>\tfrac32\sqrt x$, which is the assumption~\eqref{eq:reccond}.
\end{itemize}
Thus, \eqref{eq:rec} holds with $B=R+1$. Its l.h.s.\ vanishes by the BMT bound~\ref{inp-BMT}, 
because the points just above $(R+1,w)$ still lie below $\ell_f$.
Therefore, $\PT(Q,m)$ is equal to the sum on the r.h.s. where $1\le c\le R$, $w_B=w_{c,x'}$ and $0\le Q'<\kappa X^\sigma_c$. 
Since $X^\sigma_c=X_c+c(\alpha-\sigma)$ and $Q'$ is integer, 
for $\sigma$ close enough to $\alpha$ the last condition is equivalent to $0\le Q'\le\kappa X_c$, 
i.e.\ the sum goes over the lines $\ell_{c,x'}$ lying on or above $\ell_f$. 

The resulting formula differs from~\eqref{eq:genrank} only by the terms with $c=R$. 
They vanish by Lemma~\ref{lem:noR}, which is the only place where the condition (C) is used.
Finally, the rank $-1$ invariants on the r.h.s.\ satisfy~\eqref{eq:reccond} by the last statement of Proposition~\ref{prop:rec}.
\end{proof}

\begin{proof}[Proof of Proposition~\ref{prop:range}]
At fixed $x$, each of the conditions (A)--(C) holds on a half-line $\alpha>\mathrm{const}$, whose end point is the corresponding entry
of $\alpha_r$:
\begin{itemize}
\item (A) is $\alpha>\tfrac32\sqrt x$. 
\item (B) is $\alpha>\tfrac x{R+1}+\tfrac{R+1}2$.
\item (C) consists of one condition for each $x'=\tfrac k\kappa$, $k\ge0$: either $X_R<\tfrac k\kappa$, 
i.e.\ $\alpha>\tfrac xR+\tfrac R2-\tfrac k{\kappa R}$,
or $\alpha>A_{k/\kappa}$. This is equivalent to $\alpha>\min\big(A_{k/\kappa},\tfrac xR+\tfrac R2-\tfrac k{\kappa R}\big)$, 
and the maximum over $k$ gives $\cA(x)$. Note that  only finitely many $k$ matter since the second entry decreases with $k$.
\end{itemize}
For the explicit form, note that $\tfrac xy+\tfrac y2-\tfrac32\sqrt x=\tfrac1y(\sqrt x-y)(\sqrt x-\tfrac y2)$, which is negative
for $\tfrac y2<\sqrt x<y$ and non-negative otherwise. Taking $y=R+1$, this compares the first two entries:
the first dominates for $\tfrac{(R+1)^2}4<x<(R+1)^2$ and the second otherwise.
Furthermore, $\cA\le\tfrac xR+\tfrac R2$, which is below $\tfrac32\sqrt x$ for $\tfrac {R^2}{4}<x<R^2$, and below
$\tfrac x{R+1}+\tfrac{R+1}2$ for $x<\tfrac{R(R+1)}2$, in particular for $x\le\tfrac{(R+1)^2}4$.
Thus, in this region it is the second entry that is the largest, whereas for $\tfrac{(R+1)^2}4<x<R^2$ it is the first one.
Finally, for $x\ge R^2$, using $A_0=\tfrac xR+\tfrac R2-\tfrac{x-R^2}{4R}$
and $A_0-\tfrac32\sqrt x=\tfrac3{4R}\big(\sqrt x-R\big)^2\ge0$, one finds that 
$\cA\ge\min\big(A_0,\tfrac xR+\tfrac R2\big)=A_0\ge\tfrac32\sqrt x$, which allows us to drop the first entry.
\end{proof}

\begin{proof}[Proof of Corollary~\ref{cor:iso}]
The condition~\eqref{cond-alpha} is equivalent to $X_r\ge0$, which ensures that the wall $\ell_{r,0}$ contributes to~\eqref{eq:genrank}. 
On this wall $Q'=0$, hence by~\ref{inp-BG} only $m'=0$ contributes, with $\bfv'(r)=[\cO(rH)[1]]$ and $\mathrm{P}^{(2,w)}_{0,0}=1$. 
For $k=1$, the only rank zero factor is then $\bfv-[\cO(rH)[1]]=\bfu_*$, and the weight~\eqref{eq:W} gives~\eqref{mainterm}. 
A rank zero factor of D4 charge $r$ arises also on the walls $\ell_{r,x'}$ with $x'>0$, but its D2 charge 
$\kappa\big(\tfrac{r^2}2+x-x'\big)$ is smaller than that of $\bfu_*$.

It remains to check that $\bfu_*$ does not appear through the lower-level invariants. 
The total D4 charge of the rank zero factors at all levels of the recursion is at most $R=r+1$. 
Hence, a factor of D4 charge $r$ can appear only at the second level, on a wall $\ell_{r,x_2}$ of a class $\bfv'$ 
produced on a wall $\ell_{1,x_1}$ of $\bfv$. After undoing the twist, its D2 charge is $\kappa\big(\tfrac{r^2}2+x_1-x_2+r\big)$, 
which is smaller than that of $\bfu_*$ if $x-x_1>r$. 
To see that this is the case, note that (B) and~\eqref{cond-alpha} imply $x>\tfrac{r(r+2)}2$, and then (B) gives $\alpha>r+1$. 
At the same time, since $\ell_{1,x_1}$ lies on or above $\ell_f$, one has $\alpha\le s_{1,x_1}=\tfrac12+x-x_1$.
Combining these two inequalities, one obtains  $x-x_1>r+\tfrac12$, even a stronger result than we needed.
Note that conditions (A) and (C) were not used here, so that the argument also holds under the hypotheses of Proposition~\ref{lem:refined}.
\end{proof}

\subsection{Refined hypotheses}\label{app:refined}
\begin{proof}[Proof of Proposition~\ref{lem:refined}]
As in the proof of Theorem~\ref{thm:genrank}, we consider the point $(R+1,w)$ just below $\ell_f$, 
which lies inside $U$ due to (B). 
However, without (A), the assumption~\eqref{eq:reccond} may fail at this point, 
so that Proposition~\ref{prop:rec} cannot be applied directly. 
Instead, we follow its proof with $B=R+1$, where \eqref{eq:reccond} was used only to ensure 
that the chord of every crossed wall satisfies $b^\ell_+-b^\ell_->b^\ell_-$. 
This inequality in turn was needed for three purposes:
\begin{itemize}
\item[(a)] to prove (i)--(iii) of Lemma~\ref{lem:factors}, i.e.\ that all Jordan--H\"older factors but one have rank zero;
\item[(b)] to prove (o) of Lemma~\ref{lem:factors}, i.e.\ that the rank zero classes have no walls on or above $\ell$;
\item[(c)] to show that the lower-level invariants satisfy~\eqref{eq:reccond}.
\end{itemize}
We show that all three statements follow from (A$'$) and (B), and then use (C$'$) to remove the terms with $c=R$.

\emph{Consequence of (A$'$).} The interval $[nb_+,(1+n)b_-]$ is non-empty iff $(2n+1)\sqrt{\alpha^2-2x}\le\alpha$, 
which is equivalent to the condition on $n$ in (A$'$). Therefore, (A$'$) means that
\be
\label{eq:noint}
[nb_+,(1+n)b_-]\cap\IZ=\emptyset \quad \mbox{for all } n\ge 1.
\ee
Besides, by \ref{inp-BMT} all crossed walls lie on or above $\ell_f$, 
so that $b^\ell_-\le b_-$ and $b^\ell_+\ge b_+$ by Lemma~\ref{lem:geom}(iii).

\emph{Statement (a).} The inequalities~\eqref{eq:nplus} hold for any wall 
and imply that the integer $c_+$ belongs to $[n_+b_+,(1+n_+)b_-]$. 
By~\eqref{eq:noint}, this is impossible for $n_+\ge1$. Hence $n_+=0$, 
and the rest of the proof of (i)--(iii) of Lemma~\ref{lem:factors} is unchanged.

\emph{Statement (b).} Let $\bfu$ be a rank zero class as in Lemma~\ref{lem:factors}(o), 
so that its D4 charge satisfies $r\le b^\ell_-\le b_-$. 
Assume that it has a wall $\ell'$ on or above $\ell$ with a destabilizing sequence $F\to E_0\to G$ and chord $[b'_-,b'_+]$, 
where $b'_-\le b^\ell_-\le b_-$ and $b'_+\ge b^\ell_+\ge b_+$. As in the proof of that lemma, 
$\ch_{\le1}(F)=(n',c'H)$ with $n'\ne0$, and we can take $n'\ge1$ 
exchanging, if necessary, $F$ and $G$. Then \ref{inp-pos} gives $c'\ge n'b'_+\ge n'b_+$ and $r-c'\ge-n'b'_-$, 
so that $c'\le r+n'b'_-\le(1+n')b_-$. This contradicts~\eqref{eq:noint} with $n=n'$.

\emph{Statement (c).} By Lemma~\ref{lem:flow}(ii), 
the class $\bfv'$ satisfies~\eqref{eq:reccond} at the next level iff $2b^\ell_-<b^\ell_++c$. 
By~\eqref{eq:noint} with $n=1$, the integer $\lceil b_+\rceil$ does not belong to $[b_+,2b_-]$, 
so that $2b_-<\lceil b_+\rceil$. Therefore,
$2b^\ell_-\le 2b_-<\lceil b_+\rceil<b_++1\le b^\ell_++c$, as required.

It follows from (a) and (b) that Lemma~\ref{lem:wcf} applies to all lines $\ell_{c,x'}$ on or above $\ell_f$, 
and from (c) that Proposition~\ref{prop:rec} and Lemma~\ref{lem:cast} apply to the lower-level invariants. 
Hence, \eqref{eq:rec} holds at the point $(R+1,w)$ and, exactly as in the proof of Theorem~\ref{thm:genrank}, 
gives \eqref{eq:genrank} up to the terms with $c=R$.

\emph{Terms with $c=R$.} Such a term is labeled by $x'$ with $0\le x'\le X_R$, $m'$ and a partition of $R$, 
which must be admissible, and is proportional to 
$\mathrm{P}^{(1,w_{R,x'})}_{m',\beta'}$. The bound~\eqref{eq:m1maxp} requires $m'\le M'_{R,x'}$.
\begin{itemize}
\item 
If $x'>0$, the point $(1,w_{R,x'})$ lies on the line through $\Pi(\bfv')=(0,-x')$ of slope $s_{R,x'}-R$. 
By \ref{inp-BMT} applied to $\bfv'$, 
the invariant vanishes if this slope is smaller than $\alpha'=-\tfrac{3m'}{2\kappa x'}$. 
This is indeed the case because $\alpha'\ge-\tfrac{3M'_{R,x'}}{2\kappa x'}>s_{R,x'}-R$, where the last inequality is (C$'$).
\item 
If $x'=0$, only $m'=0$ contributes by \ref{inp-BG}, which requires $M'_{R,0}\ge0$. 
By (C$'$), this is possible only for $k=1$, 
in which case the term is proportional to $\bOm_\infty(\bfu_1)=0$.\footnote{Note that 
	$\bOm_\infty(\bfu_1)=\sum_{d|\bfu_1}d^{-2}\,\Om_\infty(\bfu_1/d)$, 
so that this condition involves not only the integer invariant of $\bfu_1$, 
but also the multi-cover contributions.}
\end{itemize}
Thus, all terms with $c=R$ vanish and \eqref{eq:genrank} holds. 
Finally, as noted in the proof of Corollary~\ref{cor:iso}, 
it does not rely on (A) and (C), and therefore applies here as well.
\end{proof}

\section{Comparison with previous results}\label{app:compare}

In this appendix, we compare the range of validity $\alpha>\alpha_r(x)$ of Theorem~\ref{thm:genrank}, given by Proposition~\ref{prop:range},
with the similar ranges in~\cite{Alexandrov:2023zjb,Alexandrov:2023ltz}.

Let us define functions $f_r(x)$ by setting
\begin{equation}\label{function f}
	f_1(x) = \left\{\!\!\!\begin{array}{ll} 
		\vspace{.1 cm}
		x+\frac12\, ,\ & \text{$0 < x \leq 1$,}\\
		\vspace{.1 cm}
		\sqrt{2x+\frac{1}{4}}\, ,\ & \text{$1 < x < \frac{15}{8}$,}\\
		\vspace{.1 cm}
		\frac{2}{3}x+ \frac{3}{4}\, ,\  & \text{$\frac{15}{8} \leq x< \frac{9}{4}$,}\\
		\vspace{.1 cm}
		\frac{1}{3}x+ \frac{3}{2}\, ,\ & \text{$\frac{9}{4} \leq x< 3$,}\\
		\vspace{.1 cm}
		\frac{1}{2}x+ 1,\ & \text{$3 \leq x$,}
	\end{array}\right.
\qquad
\begin{array}{c}
f_r(x)=\left\{\begin{array}{ll} f_1(x),\ & x<4,
	\\
	\tfrac32\sqrt x,\ & 4\le x<R^2,
	\\
	\tfrac xR+\tfrac R2,\ &x\ge R^2,
\end{array}\right.
\\
\
\\
r\ge 2, \quad R=r+1.
\end{array} 
\end{equation}
The functions $f_r$ are continuous and $f_r=f_{r-1}$ for $x<r^2$.
It was proven for $r=1$ \cite{Alexandrov:2023zjb} and $r=2$ \cite{Alexandrov:2023ltz}
and argued for general $r$ \cite[Remark~3 and \S3.3]{Alexandrov:2023ltz} that the condition $\alpha>f_r(x)$
ensures an analogue of~\eqref{eq:genrank} in which the jumps are evaluated on the line $b=R$ rather than $b=R+1$, 
so that it involves the invariants $\mathrm{P}^{(R-c,\cdot)}$ instead of $\mathrm{P}^{(R+1-c,\cdot)}$.
The idea is that the bound on $\alpha$ for $x\ge R^2$ is the analogue of condition (B) for the line $b=R$, while 
the bound for $4\le x<R^2$ is nothing but condition (A), each dominating in the respective interval.
For $x\le r^2$, on the other hand, only walls with $c<r$ appear and, as a result, 
no MSW invariants of D4 charge $r$ enter. Therefore, the formula reduces to one of lower rank, which justifies the equality $f_r=f_{r-1}$.

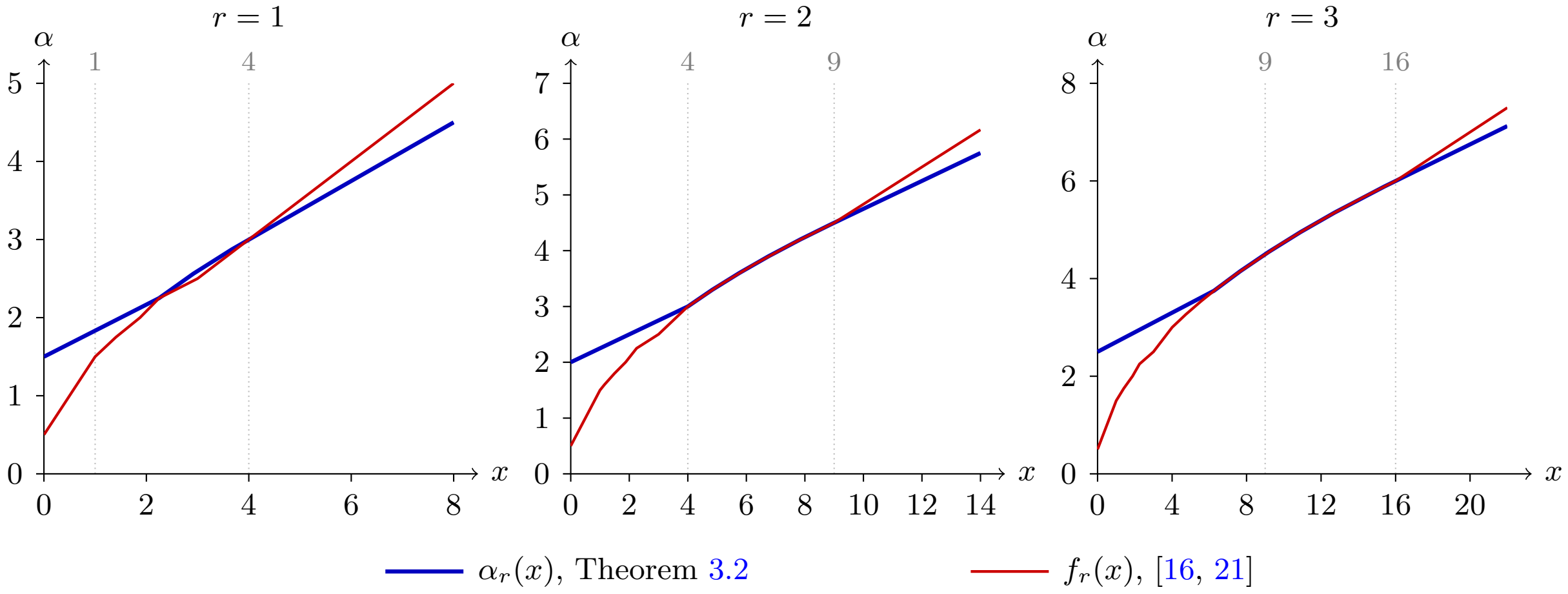
\begin{figure}[ht]
\centering
\begin{tikzpicture}[every node/.style={font=\footnotesize}]
\begin{scope}[shift={(0,0)}]
\draw[gray!50, densely dotted] (0.525,0) -- (0.525,4.0) node[above, gray] {\scriptsize $1$};
\draw[gray!50, densely dotted] (2.100,0) -- (2.100,4.0) node[above, gray] {\scriptsize $4$};
\draw[->] (0,0) -- (4.45,0) node[right] {$x$};
\draw[->] (0,0) -- (0,4.25) node[above] {$\alpha$};
\draw (0.000,0) -- (0.000,-0.08) node[below] {$0$};
\draw (1.050,0) -- (1.050,-0.08) node[below] {$2$};
\draw (2.100,0) -- (2.100,-0.08) node[below] {$4$};
\draw (3.150,0) -- (3.150,-0.08) node[below] {$6$};
\draw (4.200,0) -- (4.200,-0.08) node[below] {$8$};
\draw (0,0.000) -- (-0.08,0.000) node[left] {$0$};
\draw (0,0.800) -- (-0.08,0.800) node[left] {$1$};
\draw (0,1.600) -- (-0.08,1.600) node[left] {$2$};
\draw (0,2.400) -- (-0.08,2.400) node[left] {$3$};
\draw (0,3.200) -- (-0.08,3.200) node[left] {$4$};
\draw (0,4.000) -- (-0.08,4.000) node[left] {$5$};
\begin{scope}\clip (0,0) rectangle (4.2,4.0);
\draw[blue!75!black, very thick] plot coordinates {(0.001,1.200) (1.181,1.800) (1.532,2.050) (1.928,2.300) (4.200,3.600)};
\draw[red!80!black, thick] plot coordinates {(0.001,0.401) (0.525,1.200) (0.738,1.400) (0.985,1.600) (1.181,1.799) (1.575,2.000) (4.200,4.000)};
\end{scope}
\node[above] at (2.1,4.45) {$r=1$};
\end{scope}
\begin{scope}[shift={(5.4,0)}]
\draw[gray!50, densely dotted] (1.200,0) -- (1.200,4.0) node[above, gray] {\scriptsize $4$};
\draw[gray!50, densely dotted] (2.700,0) -- (2.700,4.0) node[above, gray] {\scriptsize $9$};
\draw[->] (0,0) -- (4.45,0) node[right] {$x$};
\draw[->] (0,0) -- (0,4.25) node[above] {$\alpha$};
\draw (0.000,0) -- (0.000,-0.08) node[below] {$0$};
\draw (0.600,0) -- (0.600,-0.08) node[below] {$2$};
\draw (1.200,0) -- (1.200,-0.08) node[below] {$4$};
\draw (1.800,0) -- (1.800,-0.08) node[below] {$6$};
\draw (2.400,0) -- (2.400,-0.08) node[below] {$8$};
\draw (3.000,0) -- (3.000,-0.08) node[below] {$10$};
\draw (3.600,0) -- (3.600,-0.08) node[below] {$12$};
\draw (4.200,0) -- (4.200,-0.08) node[below] {$14$};
\draw (0,0.000) -- (-0.08,0.000) node[left] {$0$};
\draw (0,0.571) -- (-0.08,0.571) node[left] {$1$};
\draw (0,1.143) -- (-0.08,1.143) node[left] {$2$};
\draw (0,1.714) -- (-0.08,1.714) node[left] {$3$};
\draw (0,2.286) -- (-0.08,2.286) node[left] {$4$};
\draw (0,2.857) -- (-0.08,2.857) node[left] {$5$};
\draw (0,3.429) -- (-0.08,3.429) node[left] {$6$};
\draw (0,4.000) -- (-0.08,4.000) node[left] {$7$};
\begin{scope}\clip (0,0) rectangle (4.2,4.0);
\draw[blue!75!black, very thick] plot coordinates {(0.000,1.143) (1.200,1.714) (1.452,1.886) (1.728,2.057) (2.027,2.228) (2.352,2.400) (2.666,2.555) (4.200,3.286)};
\draw[red!80!black, thick] plot coordinates {(0.000,0.286) (0.300,0.857) (0.346,0.914) (0.448,1.028) (0.563,1.144) (0.675,1.286) (0.900,1.429) (1.200,1.714) (1.519,1.929) (1.875,2.143) (2.268,2.357) (2.701,2.572) (4.200,3.524)};
\end{scope}
\node[above] at (2.1,4.45) {$r=2$};
\end{scope}
\begin{scope}[shift={(10.8,0)}]
\draw[gray!50, densely dotted] (1.718,0) -- (1.718,4.0) node[above, gray] {\scriptsize $9$};
\draw[gray!50, densely dotted] (3.055,0) -- (3.055,4.0) node[above, gray] {\scriptsize $16$};
\draw[->] (0,0) -- (4.45,0) node[right] {$x$};
\draw[->] (0,0) -- (0,4.25) node[above] {$\alpha$};
\draw (0.000,0) -- (0.000,-0.08) node[below] {$0$};
\draw (0.764,0) -- (0.764,-0.08) node[below] {$4$};
\draw (1.527,0) -- (1.527,-0.08) node[below] {$8$};
\draw (2.291,0) -- (2.291,-0.08) node[below] {$12$};
\draw (3.055,0) -- (3.055,-0.08) node[below] {$16$};
\draw (3.818,0) -- (3.818,-0.08) node[below] {$20$};
\draw (0,0.000) -- (-0.08,0.000) node[left] {$0$};
\draw (0,1.000) -- (-0.08,1.000) node[left] {$2$};
\draw (0,2.000) -- (-0.08,2.000) node[left] {$4$};
\draw (0,3.000) -- (-0.08,3.000) node[left] {$6$};
\draw (0,4.000) -- (-0.08,4.000) node[left] {$8$};
\begin{scope}\clip (0,0) rectangle (4.2,4.0);
\draw[blue!75!black, very thick] plot coordinates {(0.000,1.250) (1.193,1.875) (1.462,2.075) (1.757,2.275) (2.080,2.476) (2.430,2.676) (2.936,2.941) (4.200,3.562)};
\draw[red!80!black, thick] plot coordinates {(0.000,0.251) (0.191,0.749) (0.268,0.874) (0.359,1.001) (0.430,1.125) (0.573,1.250) (0.765,1.501) (0.907,1.635) (1.061,1.768) (1.238,1.910) (1.428,2.051) (1.848,2.334) (2.121,2.500) (2.414,2.667) (2.724,2.833) (3.055,3.000) (4.200,3.750)};
\end{scope}
\node[above] at (2.1,4.45) {$r=3$};
\end{scope}
\draw[blue!75!black, very thick] (3.5,-1.0) -- (4.3,-1.0) node[right, black] {$\alpha_r(x)$, Theorem~\ref{thm:genrank}};
\draw[red!80!black, thick] (9.5,-1.0) -- (10.3,-1.0) node[right, black] {$f_r(x)$, \cite{Alexandrov:2023zjb,Alexandrov:2023ltz}};
\end{tikzpicture}
\caption{The lower bounds $\alpha_r(x)$ of the range of validity of Theorem~\ref{thm:genrank} (blue) 
	and $f_r(x)$ of~\cite{Alexandrov:2023zjb,Alexandrov:2023ltz} (red) for $r=1,2,3$ and $\kappa=1$. 
	The dotted lines mark $x=r^2$ and $x=R^2$.
	For $x>R^2$, the condition $\alpha>\alpha_r(x)$ is weaker than 
	$\alpha>f_r(x)$. 	}
\label{fig:falpha}
\end{figure}

A direct comparison of $\alpha_r(x)$ and $f_r(x)$ shows the following (see also Figure~\ref{fig:falpha}):
\be
\begin{array}{ll} 
	\alpha_1> f_1,\ & x<\tfrac94 \mbox{ and } \tfrac94<x<4, 
	\\
	\alpha_1=f_1, \ & x=\tfrac94 \mbox{ and } 4,
	\\
	\alpha_1<f_1, \ &x>4,
\end{array} 
\qquad
\begin{array}{ll} 
	\alpha_r> f_r,\ & x<\tfrac{(R+1)^2}4\, , 
	\\
	\alpha_r=f_r, \ & \tfrac{(R+1)^2}4\le x\le R^2,
	\\
	\alpha_r<f_r, \ &x>R^2.
\end{array} 
\ee
Indeed, consider first the case $r\ge2$.
For $x<4$, $\alpha_r=\tfrac x{R+1}+\tfrac{R+1}2\ge\tfrac x4+2>f_1$, where the middle inequality holds since $(R+1)^2\ge16>2x$, 
and the last one follows by comparing with $f_1$ piece by piece.
For $4\le x<\tfrac{(R+1)^2}4$, one finds
$\alpha_r-f_r=\tfrac1{R+1}\big(\sqrt x-\tfrac{R+1}2\big)\big(\sqrt x-R-1\big)>0$. 
For $\tfrac{(R+1)^2}4\le x<R^2$, the equality $\alpha_r=f_r$ is obvious. 
At $x=R^2$, $\cA=A_0=\tfrac{3R}2=f_r$, while $\tfrac x{R+1}+\tfrac{R+1}2<\tfrac{3R}2$.
For $x>R^2$, $f_r-\tfrac x{R+1}-\tfrac{R+1}2=\tfrac x{R(R+1)}-\tfrac12>0$,
and in $\cA$ the term $k=0$ is at most $A_0=f_r-\tfrac{x-R^2}{4R}$, while the terms $k\ge1$ are at most $f_r-\tfrac 1{\kappa R}$.
The same argument works for $r=1$. Finally, the case $r=1$, $x\le 4$ follows by comparing $f_1$ with $\alpha_1$ piece by piece.

The main conclusion of this analysis is that for $x>R^2$, 
Theorem~\ref{thm:genrank} imposes weaker conditions on charges than the analysis of \cite{Alexandrov:2023ltz} assumes.
Note that where the two sets of conditions hold, the corresponding expressions for $\PT(Q,m)$ should coincide.
Finally, since $f_r$ provides only a sufficient condition, the above does not exclude that the formula evaluated at $b=R$ 
also holds somewhat below $f_r$.

\section{Alternative representation}\label{app:second}

Whereas the solution of the modular anomaly equation described in Section \ref{sec-solh3k1} was perfect for the purposes
of this paper, it cannot be used to go to higher D4-brane charges $r\ge 4$.
The problem is that in such cases the representation \eqref{exp-hg} involves anomalous coefficients 
with charges $r_i$ not all equal to 1, e.g., $\gi{2,1,1}$ for $r=4$, for which the solution in terms of Vafa--Witten invariants
is not applicable. In such a situation, we are forced to use another solution given in \cite{Alexandrov:2024wla},
which works for any set of charges $r_i$ and also does not require $\kappa$ to be 1.
Therefore, to facilitate a future construction of the generating functions for higher D4 charges,
we provide here an alternative form of $h_3$, which is based on the solution for anomalous coefficients
in terms of indefinite theta series. 

The new representation has a form almost identical to \eqref{eq:h1h2} and \eqref{eq:h3AB},
\bea
h_{2,\mu}&=&\hhp_{2,\mu}+(-1)^{\mu+1}\chGi{1;1,1}_{\mu+1}\,h_1^2,
\label{eq:h2AB2}\\
h_{3,\mu}&=& \hhp_{3,\mu}+2\,h_1\sum_{\nu=0,1}(-1)^\nu\chGi{1;2,1}_{2\mu-3\nu}\,\hhp_{2,\nu-1}
+\gi{1,1,1}_\mu\,h_1^3 ,
\label{eq:h3AB2}
\eea
where we put primes on the holomorphic modular ambiguities to distinguish them from those appearing in the main text,
and the solutions for the anomalous coefficients, $H_\nu$, $\Gi{3}_\nu$ and $\tfrac19\vwgi{3,\mu}$, are replaced by 
new ones, $\chGi{1;1,1}_\nu$, $\chGi{1;2,1}_\nu$ and $\gi{1,1,1}_\mu$. 
The first two functions can be extracted from \cite[Eq.(5.71)]{Alexandrov:2024wla} by setting 
there (cf. \eqref{sol-n=2})
\be
\gi{r_1,r_2}_{\mu,\mu_1,\mu_2}(\tau)=r_0\,\delta^{(\kappa r_0)}_{\Delta\mu}
\chGi{\kappa;r_1,r_2}_{\mu_{12}}(\tau),
\label{sol-n=2new}
\ee
while the third one is given explicitly in Eq. (5.99) of that paper. 
Moreover, in the same paper it was shown that the two systems of solutions are mutually consistent:
for two charges their difference is a weakly holomorphic modular form, and for three unit charges the
combination (H.9) of~\cite{Alexandrov:2024wla} is a weak Jacobi form. 

The holomorphic modular ambiguities, $\hhp_{2,\mu}$ and $\hhp_{3,\mu}$, can be found either from the knowledge of the polar terms 
of $h_{2,\mu}$ and $h_{3,\mu}$, or by simply equating \eqref{eq:h2AB2} and \eqref{eq:h3AB2} to 
\eqref{eq:h1h2} and \eqref{eq:h3AB}, respectively.
The result is given by (cf. \eqref{eq:h2hat}, \eqref{eq:h0} and \eqref{eq:ABt})
\bea
	\hhp_{2,\mu}&=&\frac1{\eta^{100}}\biggl[\Bigl({-}\tfrac{769025}{15479341056}\,E_6^8-\tfrac{61721605}{46438023168}\,E_4^3E_6^6
	-\tfrac{73749721}{278628139008}\,E_4^6E_6^4
	\nn\\
	&&+\tfrac{105536009}{69657034752}\,E_4^9E_6^2+\tfrac{32838437}{278628139008}\,E_4^{12}\Bigr)\ths{1}_\mu
	\label{eq:h2hatprime}\\
	&&+\Bigl(\tfrac{5204075}{1934917632}\,E_4E_6^7+\tfrac{119791355}{11609505792}\,E_4^4E_6^5-\tfrac{22177483}{2902376448}\,E_4^7E_6^3
	-\tfrac{65245201}{11609505792}\,E_4^{10}E_6\Bigr)D\ths{1}_\mu\biggr]
	\nn 
\eea
and 
\begin{equation}
	\hhp_{3,\mu}=\eta^{-162}\big(A'(E_4,E_6)\,\vartheta_\mu+B'(E_4,E_6)\,D\vartheta_\mu\big),
\end{equation}
where
\begin{equation}\label{eq:ABprime}
	\begin{aligned}
		A'={}&{-}\tfrac{581018549075}{1247968747541495808}\,E_6^{13}-\tfrac{84414516527735}{1455963538798411776}\,E_4^3E_6^{11}
		-\tfrac{870362819696431}{1941284718397882368}\,E_4^6E_6^9
		\\
		&-\tfrac{496397390262479}{1247968747541495808}\,E_4^9E_6^7+\tfrac{7598248834962641}{14559635387984117760}\,E_4^{12}E_6^5
		+\tfrac{572853807982517}{1617737265331568640}\,E_4^{15}E_6^3
		\\
		&+\tfrac{356755400749033}{12479687475414958080}\,E_4^{18}E_6,
		\\
		B'={}&{-}\tfrac{104729893945975}{2911927077596823552}\,E_4E_6^{12}-\tfrac{267441074145985}{161773726533156864}\,E_4^4E_6^{10}
		-\tfrac{7766498669137493}{1091972654098808832}\,E_4^7E_6^8
		\\
		&-\tfrac{10160031547056449}{10919726540988088320}\,E_4^{10}E_6^6+\tfrac{36129415062421319}{4853211795994705920}\,E_4^{13}E_6^4
		+\tfrac{48753398885118181}{21839453081976176640}\,E_4^{16}E_6^2
		\\
		&+\tfrac{172746022588627}{3119921868853739520}\,E_4^{19}
	\end{aligned}
\end{equation}
are modular forms of weights 78 and 76, respectively.
Note that since the new anomalous coefficients have deeper poles than those of the first prescription 
(e.g., $\chGi{1;1,1}_0=\tfrac7{497664}\,\q^{-1}+\cdots$ versus $H_0=-\tfrac1{12}+\cdots$),
the modular functions have poles beyond the Bogomolov bound (see Table \ref{tab:modparts}) which, of course, has no physical effect.

\begin{table}[ht]
\centering\footnotesize
\renewcommand{\arraystretch}{1.7}
\begin{tabular}{|r|l|l||r|l|l|}
\hline
& $\hh_2$ & $\hhp_2$ & & $\hh_3$ & $\hhp_3$\\\hline
$\mu=0$: $\q^{-19/6}$ & $7$ & $\tfrac{48631}{6912}$ & $\q^{-51/8}$ & $0$ & $\tfrac{161}{2293235712}$\\\cdashline{4-6}
$\q^{-13/6}$ & $-1725$ & $-\tfrac{17970053}{10368}$ & $\q^{-43/8}$ & $13$ & $\tfrac{130581007079}{10032906240}$\\
$\q^{-7/6}$ & $202637$ & $\tfrac{6451827551}{31104}$ & $\q^{-35/8}$ & $-\tfrac{6871}2$ & $-\tfrac{165815721632569}{48157949952}$\\
$\q^{-1/6}$ & $-\tfrac{39200864}3$ & $-\tfrac{123197091263}{15552}$ & $\q^{-3/8}$ & $\tfrac{2186977612427}{54}$ & $-\tfrac{4000847987029234373129}{48157949952}$\\\hline
$\mu=\pm1$: $\q^{-47/12}$ & $0$ & $-\tfrac{7}{55296}$ & $\q^{-161/24}$ & $0$ & $\tfrac{35}{41278242816}$\\\cdashline{1-3}
$\q^{-35/12}$ & $-\tfrac92$ & $-\tfrac{181637}{41472}$ & $\q^{-137/24}$ & $0$ & $\tfrac{12859829}{22932357120}$\\\cdashline{4-6}
$\q^{-23/12}$ & $1138$ & $\tfrac{556704863}{497664}$ & $\q^{-113/24}$ & $33$ & $\tfrac{36216614609629}{1083553873920}$\\
$\q^{-11/12}$ & $-\tfrac{5525941}6$ & $-\tfrac{115520626453}{124416}$ & $\q^{7/24}$ & $\tfrac{105153708645827}6$ & $\tfrac{180072734201539590569467637}{13002646487040}$\\\hline
\end{tabular}
\caption{First coefficients of the modular parts of $h_2$ and $h_3$ in the first ($\hh_r$) and second ($\hhp_r$) representations. 
	The dashed lines mark the Bogomolov bound \eqref{MSWbound}, $\hq_0^{\max}=\tfrac{19}6$ for $r=2$ and $\tfrac{43}8$ for $r=3$: 
	the terms above them lie beyond the bound and appear only in the second representation. For $h_{2,0}$, 
	both expansions start at the bound.}\label{tab:modparts}
\end{table}

\providecommand{\href}[2]{#2}\begingroup\raggedright\endgroup

\end{document}